\documentclass[11pt]{article}
\usepackage{custom_tex}
\usepackage{url}
\usepackage{microtype}
\usepackage{etoolbox}
\usepackage{placeins}
\usepackage{adjustbox}
\AtBeginEnvironment{table}{\singlespacing}
\AtBeginEnvironment{figure}{\singlespacing}

\renewcommand{\theassumption}{A\arabic{assumption}}

\title{Self-Normalized Conditional Independence Testing for Time Series with Conditional Generators}
\author{Paizhe Xie, Yi Zhang, Yun Yang and Xiaofeng Shao
\thanks{Paizhe Xie is a PhD student and Yi Zhang is a postdoctoral fellow in the Department of Statistics and Data Science at Washington University in St. Louis. Yun Yang is an Associate Professor in the Department of Mathematics at the University of Maryland, College Park. Xiaofeng Shao is a Professor in the Department of Statistics and Data Science and the Department of Economics at Washington University in St. Louis. Emails: {\tt xiep@wustl.edu}, {\tt yiz@wustl.edu}, {\tt yy84@umd.edu}, and {\tt shaox@wustl.edu}. Shao's research is partially supported by NSF grant 2524356.}\\
}
\date{}
\begin{document}

\maketitle

\begin{abstract}
Conditional independence testing plays an important role in studying predictive relationships and assessing model assumptions in time series. We propose a nonparametric test that combines conditional generative learning with self-normalization. We construct a residualized kernel process using two conditional mean embeddings estimated from samples drawn from conditional generators. Through temporal sample splitting and a data-dependent projection, we reduce inference on its infinite-dimensional mean to inference on the mean of a scalar process. The resulting self-normalized statistic has a pivotal limiting null distribution without resampling or long-run covariance estimation. We establish the double robustness property of the proposed test under temporal dependence, showing that the test statistic is asymptotically equivalent to its oracle counterpart under the null when both conditional mean embeddings are estimated at polynomial rates and the product of their root mean squared estimation errors is of order $o(n^{-1/2})$. We further characterize its power against Pitman local alternatives. To establish sufficient conditions for the required estimation rates, we develop energy-risk bounds for neural conditional generators under temporal dependence and derive explicit convergence rates in terms of compositional smoothness and mixing coefficients. Simulation studies examine the finite-sample performance of the test in assessing the Markov property, distributional Granger causality, and exogeneity. In real data applications, we assess Markov order in monthly temperature and daily PM$_{2.5}$ series and study predictability between stock index returns and trading volume.
\end{abstract}

\section{Introduction}
\label{sec:introduction}

Conditional independence provides a common formulation of several important hypotheses in time series analysis, including the Markov property \citep{zhou2023testing}, Granger noncausality \citep{granger1969causal}, and exogeneity restrictions \citep{blundell2007exogeneity}. It also plays an important role in learning causal structures from multivariate time series \citep{runge2019causal}. Many existing testing procedures focus on conditional mean independence \citep{SongTaamouti2018, hui2025granger} or a prescribed collection of conditional moments \citep{nishiyama2011consistent}, and may therefore fail to detect dependence in other features of the conditional distribution. For example, past trading volume may help predict the volatility or tail behavior of stock returns without improving prediction of their mean. Conditional independence testing allows us to detect such predictive relationships by accounting for the entire conditional distribution.

In this paper, we consider testing conditional independence for a strictly stationary sequence of random vectors $(X_t,Y_t,Z_t)_{t\in\mathbb Z}$. Specifically, we test the null hypothesis $H_0:X_1\indep Y_1\mid Z_1$, which, by stationarity, is equivalent to $X_t\indep Y_t\mid Z_t$ for every $t$. By allowing $X_t$, $Y_t$, and $Z_t$ to contain observations at different time points, we can formulate a number of testing problems in time series analysis as tests of $H_0$. For example, the first-order Markov property states that, given the current observation, the conditional distribution of the next observation does not depend on earlier observations. Formally, a stationary time series $\{W_t\}$ satisfies the first-order Markov property if and only if
\begin{equation}
    \label{eq1}
    W_{t+q} \indep (W_t^\top,\ldots,W_{t+q-2}^\top)^\top
    \mid W_{t+q-1}
\end{equation}
for all $q\ge 2$ \citep{zhou2023testing}. For a fixed $q$, this restriction corresponds to $H_0$ with $X_t=W_{t+q}$, $Y_t=(W_t^\top,\ldots,W_{t+q-2}^\top)^\top$, and $Z_t=W_{t+q-1}$.

Similarly, $\{X_t\}$ does not Granger-cause $\{Y_t\}$ in distribution if the history of $\{X_t\}$ provides no additional information about the conditional distribution of the next observation of $\{Y_t\}$ given the history of $\{Y_t\}$ and other relevant variables. This can be expressed as $Y_{t+1}\indep\overline X_t\mid(\overline Y_t,\overline Z_t)$, where $\overline X_t$, $\overline Y_t$, and $\overline Z_t$ denote the respective histories up to time $t$, with $\{Z_t\}$ representing additional control variables. Finite-lag versions of this hypothesis take the form of $H_0$. Another example is exogeneity testing \citep{blundell2007exogeneity}. Consider a structural model $Y_t=g(X_t,U_t)$ with regressor $X_t$, unobserved error $U_t$, and instrument $Z_t$. If $U_t$ is independent of the pair $(X_t,Z_t)$, then the instrument provides no additional information about the conditional distribution of $Y_t$ given $X_t$. Thus, although the exogeneity condition $U_t\indep(X_t,Z_t)$ involves an unobserved variable, it implies the testable restriction $Y_t\indep Z_t\mid X_t$; see Section~\ref{subsec:exog}.

Despite its broad applicability, nonparametric conditional independence testing is a challenging statistical problem. Even for independent observations, \citet{shah2020hardness} show that without further restrictions on the underlying distributions, no uniformly valid test with nontrivial power exists over broad classes of continuous distributions. In time series applications, conditioning on multiple lags can lead to high-dimensional conditioning variables, making nonparametric estimation of conditional distributions particularly difficult. Temporal dependence further complicates both nuisance estimation and test calibration. In particular, calibration methods based on long-run covariance estimation or block resampling often require the choice of a bandwidth or block length, which can substantially affect the finite-sample performance of the test.

Existing methods differ in how they characterize conditional independence and estimate the associated nuisance functions. For i.i.d.\ data, one approach characterizes conditional independence through embeddings in reproducing kernel Hilbert spaces (RKHSs) \citep{fukumizu2007kernel,zhang2011kernel}, with more recent work using sample splitting to control the effects of nuisance estimation \citep{pogodin2025practical}. An alternative approach is the generalized covariance measure of \citet{shah2020hardness}, which uses the covariance between regression residuals and achieves asymptotic validity when the product of the two regression errors is sufficiently small. This approach requires only the estimation of conditional means but is generally not consistent against all alternatives to conditional independence.

For time series data, \citet{su2007characteristic} and \citet{wang2018characteristic} develop nonparametric tests based on conditional characteristic functions estimated by smoothing or nonparametric regression. The generalized covariance measure has also recently been extended to temporally dependent observations. In particular, \citet{shi2026conditional} develop the generalized temporal covariance measure, using variance weighting to improve power and stability conditions to avoid sample splitting, while \citet{wiecksosa2025dynamicgeneralizedcovariancemeasure} propose the dynamic generalized covariance measure for locally stationary processes, with test calibration based on long-run covariance estimation and simulation. As in the i.i.d.\ setting, these covariance-based methods simplify nuisance estimation by focusing on conditional means but have power against more restricted classes of alternatives than tests based on conditional characteristic functions.

A common difficulty in implementing tests based on conditional characteristic functions or kernel embeddings is the need to estimate conditional expectations of a large collection of functions. Conditional generative learning \citep{shen2025engression,ChaiFanGu2026} provides a way to estimate these expectations using a single generative model for each conditional distribution. Once a conditional generator is fitted, conditional expectations can be approximated by Monte Carlo averages of generated samples, without explicitly estimating a conditional density or fitting a separate regression model for each function. Neural conditional generators can also exploit compositional structure in the underlying data-generating mechanism to mitigate the curse of dimensionality \citep{kohler2021rate,ChaiFanGu2026}. These advantages have motivated their use in conditional independence testing. For i.i.d.\ data, \citet{shi2021double} use conditional generative adversarial networks to construct doubly robust tests based on transformed residuals, while \citet{zhang2026doubly} develop a measure of conditional independence based on the maximum mean discrepancy (MMD) and a corresponding doubly robust test. Related work on time series includes the tests of the Markov property by \citet{zhou2023testing} and Granger noncausality in mean by \citet{hui2025granger}. These two methods are developed for specific testing problems and rely on bootstrap procedures for test calibration.

Building on these developments, we propose a general nonparametric conditional independence test for stationary time series that combines conditional generative learning with self-normalization (SN). Our starting point is the MMD measure of conditional independence introduced by \citet{zhang2026doubly}, which can be expressed as the squared norm of the expectation of a tensor-valued residual process in an RKHS. We divide the observed time series into two contiguous segments and estimate the two conditional mean embeddings on each segment using samples drawn from conditional generators fitted on the other segment. The empirical mean of the resulting residual process on the first segment provides a direction onto which the residuals on the second segment are projected. This projection reduces inference on an infinite-dimensional mean to inference on the mean of a scalar process. We then use self-normalization \citep{lobato2001,shao2010} to account for temporal dependence in the projected process and obtain a pivotal limiting null distribution without resampling or long-run covariance estimation. The combination of sample splitting and projection was developed in the literature on dimension-agnostic inference \citep{kim2024dimension,JMLR:v24:23-0248} and has recently been used together with self-normalization by \citet{ghoshal2026resampling} for nonparametric time series inference, including unconditional independence testing. To our knowledge, our method is the first to combine conditional generative learning with self-normalization for general conditional independence testing in time series.

Table~\ref{tab:ci_methods} compares the proposed test with several existing methods for time series. Among these methods, the characteristic function-based test of \citet{wang2018characteristic} also targets general conditional independence and admits fixed asymptotic critical values, but requires a smoothing bandwidth for nuisance estimation. Our test retains these features while allowing flexible nuisance estimation through conditional generative models.

\begin{table}[!htbp]
\centering
\caption{Comparison of conditional independence tests and related testing methods for time series.}
\label{tab:ci_methods}
\smallskip
\small
\newcommand{\ciYes}{\ensuremath{\checkmark}}
\newcommand{\ciNo}{\textendash}
\begin{tabular*}{\linewidth}{@{\extracolsep{\fill}}lcccc@{}}
\toprule
Method & \shortstack{General\\CI test}
       & \shortstack{Generator-based\\nuisance estimation}
       & \shortstack{No smoothing bandwidth\\or lag-window selection}
       & \shortstack{Fixed asymptotic\\critical values} \\
\midrule
SM                & \ciYes & \ciNo  & \ciNo  & \ciYes \\
CCF               & \ciNo  & \ciYes & \ciYes & \ciNo  \\
DRGCT             & \ciNo  & \ciYes & \ciYes & \ciNo  \\
Adaptive GTCM     & \ciNo  & \ciNo  & \ciYes & \ciNo  \\
dGCM              & \ciNo  & \ciNo  & \ciNo  & \ciNo  \\
\midrule
\textbf{SN (this paper)}
                  & \ciYes & \ciYes & \ciYes & \ciYes \\
\bottomrule
\end{tabular*}
\par\smallskip
\begin{minipage}{\linewidth}
\footnotesize
\emph{Notes.} SM: \cite{wang2018characteristic};
CCF: \cite{zhou2023testing};
DRGCT: \cite{hui2025granger};
Adaptive GTCM: \cite{shi2026conditional};
dGCM: \cite{wiecksosa2025dynamicgeneralizedcovariancemeasure}.
A general CI test refers to a test formulated for general conditional
independence hypotheses, rather than one designed for a specific
testing problem or a restricted form of conditional dependence.
Generator-based nuisance estimation refers to the use of conditional
generative models to estimate conditional distributions or their
functionals, rather than directly estimating the required conditional
expectations through regression or smoothing.
Bandwidth and lag-window selection refer to smoothing in nuisance
estimation and long-run covariance estimation, respectively.
\end{minipage}
\end{table}

Extending the approach of \citet{JMLR:v24:23-0248} or  \citet{ghoshal2026resampling} from unconditional to conditional independence testing introduces additional difficulties in the asymptotic analysis. Unlike in the i.i.d.\ setting, the observations used to fit the conditional generators and those used to evaluate them remain dependent after sample splitting. Moreover, because the self-normalizer is constructed from the partial sums of the projected residuals, we need to control the effects of estimating the conditional mean embeddings uniformly over all partial sums, rather than only at the end of the sample. By combining a coupling argument with a maximal inequality for dependent observations, we establish, under suitable mixing and regularity conditions, the asymptotic equivalence of the proposed statistic and its oracle counterpart based on the true conditional mean embeddings under the null. Specifically, if $r_{X,n}$ and $r_{Y,n}$ denote the root mean squared errors in estimating the conditional mean embeddings of $X$ and $Y$ given $Z$, respectively, it suffices that both errors converge to zero at polynomial rates and their product satisfies $r_{X,n}r_{Y,n}=o(n^{-1/2})$. This extends the double robustness property established for i.i.d.\ observations \citep{shi2021double,zhang2026doubly} to temporally dependent observations and allows both conditional mean embeddings to be estimated at rates considerably slower than the parametric rate. For example, convergence at a polynomial rate faster than $n^{-1/4}$ for each embedding is sufficient. We also characterize the asymptotic power of the proposed test against Pitman local alternatives of order $n^{-1/2}$.

To establish conditions under which these convergence rates can be achieved, we study neural conditional generators trained on temporally dependent observations using engression \citep{shen2025engression}, a method for conditional distribution estimation based on the energy score. Recent theoretical studies of conditional generative learning based on the energy score have focused on independent observations \citep{huang2026theoreticalengression,ChaiFanGu2026,ChenGuoShen2026,wang2026identifiable}. To our knowledge, we establish the first energy-risk bounds for engression under temporal dependence. Our bounds account for neural network approximation, statistical estimation, Monte Carlo approximation of the training objective, and optimization errors, and show explicitly how the convergence rate depends on the decay of the mixing coefficients. When the true conditional generator has a compositional structure, the convergence rate depends on the smoothness and input dimensions of its constituent functions rather than the ambient input dimension. While \citet{ChaiFanGu2026} study compositional structure in conditional quantile functions and \citet{wang2026identifiable} extend the analysis to multivariate responses through a triangular representation, we impose compositional structure directly on the joint conditional generator without requiring monotonicity. We further relate the energy distance to the kernel MMD through their spectral representations, allowing us to derive convergence rates for the estimated conditional mean embeddings from the energy-risk bounds. This leads to explicit conditions on the smoothness of the conditional generators and the strength of temporal dependence under which the proposed test is asymptotically valid. Beyond conditional independence testing, these results also provide a theoretical justification for conditional distribution estimation using engression with dependent observations.

The remainder of the paper is organized as follows. Section~\ref{sec: method} introduces the proposed test, and
Section~\ref{sec:asymptotic_theory} develops its asymptotic theory.
Section~\ref{sec:generator_converge} establishes convergence rates for
neural conditional generators under temporal dependence.
Section~\ref{sec:simulations} examines the finite-sample performance
of the proposed test through simulations, and
Section~\ref{sec:real_data} presents an empirical application to the
relationship between stock returns and trading volume.
Section~\ref{sec:conclude} concludes the paper.
Proofs, implementation details, additional numerical results, and empirical applications are provided in the supplementary material.

\section{Self-Normalized Conditional Independence Test}
\label{sec: method}
We consider testing $H_0:X_1\indep Y_1\mid Z_1$ against general conditional dependence for a strictly stationary time series $\{O_t=(X_t^\top,Y_t^\top,Z_t^\top)^\top\}_{t\in\mathbb Z}$. Let $X_t\in\mathbb R^{d_X}$, $Y_t\in\mathbb R^{d_Y}$, and $Z_t\in\mathbb R^{d_Z}$, where $d_X,d_Y,d_Z$ are fixed positive integers, and denote the common marginal distribution of $O_t$ by $P_{XYZ}$. Given observations $\{O_t\}_{t=1}^{2n}$, we construct a self-normalized test using conditional generators.

\subsection{A population measure of conditional independence}

The null hypothesis concerns only the common marginal distribution $P_{XYZ}$. Temporal dependence therefore affects the estimation and calibration of a measure of conditional independence, but not its population definition. In this subsection, we revisit the population measure introduced by \citet{zhang2026doubly} and formulate it in terms of the mean of a stationary RKHS-valued process, which forms the basis of our subsequent test construction.

The generalized covariance measure of \citet{shah2020hardness} and its extensions to time series exploit the fact that under conditional independence, the regression residuals $X_t-\E{X_t\mid Z_t}$ and $Y_t-\E{Y_t\mid Z_t}$ are uncorrelated, provided that the relevant moments exist. However, a vanishing covariance between these residuals does not fully characterize conditional independence. To capture more general forms of conditional dependence, we consider conditional covariances between functions of $X_t$ and $Y_t$ drawn from sufficiently rich function classes. Kernel embeddings provide a convenient way to represent the corresponding regression residuals simultaneously.

To formalize this idea, let $\cK_X,\cK_Y,\cK_Z$ be symmetric positive-definite kernels on $\mathbb R^{d_X}$, $\mathbb R^{d_Y}$, and $\mathbb R^{d_Z}$, with associated RKHSs $\mh_X,\mh_Y,\mh_Z$, respectively. Let $\mh_0=\mh_X\otimes\mh_Y\otimes\mh_Z$ denote the RKHS associated with the product kernel $\cK_0=\cK_X\times\cK_Y\times\cK_Z$. To represent the conditional expectations of functions in $\mh_X$ and $\mh_Y$, we define, for $S\in\{X,Y\}$, the conditional mean embedding $g_S(z)=\E{\cK_S(S_t,\cdot)\mid Z_t=z}$ for $P_Z$-almost every $z$. By stationarity, $g_S$ does not depend on $t$. By the reproducing property, $\langle g_S(z),f\rangle_{\mh_S}=\E{f(S_t)\mid Z_t=z}$ for any $f\in\mh_S$. Thus, the centered kernel feature $\cK_S(S_t,\cdot)-g_S(Z_t)$ can be viewed as an RKHS-valued regression residual that simultaneously represents the residuals $f(S_t)-\E{f(S_t)\mid Z_t}$ for all $f\in\mh_S$.

Using these RKHS-valued residuals, we define the stationary tensor-valued process $\{\Phi(O_t)\}_{t\in\mathbb Z}$, where
\[
    \Phi_t:=\Phi(O_t)=
    \big[\cK_X(X_t,\cdot)-g_X(Z_t)\big]
    \otimes\big[\cK_Y(Y_t,\cdot)-g_Y(Z_t)\big]
    \otimes\cK_Z(Z_t,\cdot).
\]
By the reproducing property, for any $f_X\in\mh_X$, $f_Y\in\mh_Y$, and $f_Z\in\mh_Z$, we have
\[
    \big\langle \E{\Phi(O_t)},f_X\otimes f_Y\otimes f_Z
    \big\rangle_{\mh_0}
    =\E{\mathrm{Cov}\big(f_X(X_t),f_Y(Y_t)\mid Z_t\big)f_Z(Z_t)}.
\]
Thus, the mean of $\Phi(O_t)$ represents weighted averages of conditional covariances between functions of $X_t$ and $Y_t$, with weights ranging over functions in $\mh_Z$. The factor $\cK_Z(Z_t,\cdot)$ helps detect conditional covariances that may cancel when averaged over $P_Z$. Under $H_0$, all such conditional covariances vanish, motivating the use of $\|\E{\Phi(O_t)}\|_{\mh_0}^2$ as a measure of conditional dependence. This quantity coincides with the MMD-based measure of conditional independence (MMDCI) introduced by \citet{zhang2026doubly}, that is, $\mathrm{MMDCI}(P_{XYZ})=\|\E{\Phi(O_t)}\|_{\mh_0}^2$. An alternative interpretation of MMDCI is that it measures the discrepancy between $P_{XYZ}$ and the reference distribution $P_ZP_{X\mid Z}P_{Y\mid Z}$, which preserves the conditional marginal distributions of $X_t$ and $Y_t$ given $Z_t$ but removes their conditional dependence.

To represent $\mathrm{MMDCI}(P_{XYZ})$ in terms of conditional generators, we invoke the noise-outsourcing lemma (see Theorem~6.10 of \citet{kallenberg2002foundations} and Lemma~2.1 of \citet{zhou2022deep}). For any integer $d_{\xi}\geq1$, there exist measurable functions $G_X^*$ and $G_Y^*$ such that $\widetilde X_t=G_X^*(\kappa_t,Z_t)$ and $\widetilde Y_t=G_Y^*(\eta_t,Z_t)$ have the same conditional distributions given $Z_t$ as $X_t$ and $Y_t$, respectively, where $\{(\kappa_t,\eta_t)\}_{t\in\mathbb Z}$ are i.i.d.\ pairs of independent random vectors with common distribution $P_{\xi}=\mathrm{Unif}([0,1]^{d_{\xi}})$, independent of the observed process. By construction, $(\widetilde X_t,\widetilde Y_t)\indep(X_t,Y_t)\mid Z_t$ and $\widetilde X_t\indep\widetilde Y_t\mid Z_t$. Hence, $\{(\widetilde X_t,\widetilde Y_t,Z_t)\}_{t\in\mathbb Z}$ is a strictly stationary process with common marginal distribution $P_{\widetilde X_t\widetilde Y_tZ_t}=P_ZP_{X\mid Z}P_{Y\mid Z}$. Expanding the tensor product in $\Phi(O_t)$ and taking conditional expectations yields
\[
    \E{\Phi(O_t)}
    =\E{\cK_0(O_t,\cdot)}
    -\E{\cK_0((\widetilde X_t,\widetilde Y_t,Z_t),\cdot)}.
\]
Consequently, MMDCI is the squared MMD between $P_{XYZ}$ and $P_{\widetilde X_t\widetilde Y_tZ_t}$. The following assumption specifies conditions on the kernels under which this measure vanishes if and only if $H_0$ holds.

\begin{assumption}[Kernel conditions]
    \label{assump:MMDCI}
    The kernels $\cK_X$, $\cK_Y$, and $\cK_Z$ are uniformly bounded, i.e., $\sup_{s\in\mathbb R^{d_S}}\cK_S(s,s)\leq C_S<\infty$ for $S\in\{X,Y,Z\}$. In addition, at least one of the following conditions holds:
    \begin{enumerate}[(a)]
        \item The product kernel $\cK_0$ is characteristic.
        \item $\mh_X\otimes\mh_Z$ is dense in $L_2(\mathbb R^{d_X+d_Z},P_{XZ})$, and $\mh_Y$ is dense in $L_2(\mathbb R^{d_Y},P_Y)$.
        \item $\mh_Z$ is dense in $L_2(\mathbb R^{d_Z},P_Z)$, and $\cK_X$ and $\cK_Y$ are continuous characteristic kernels.
    \end{enumerate}
\end{assumption}

The three conditions in Assumption~\ref{assump:MMDCI} provide alternative ways to ensure that the kernel embeddings retain sufficient information to characterize conditional independence. In particular, a characteristic kernel induces a one-to-one mapping from probability distributions to their kernel mean embeddings \citep[Section~2.2]{fukumizu2007kernel}. Condition (a) is satisfied, for example, when $\cK_X$, $\cK_Y$, and $\cK_Z$ are Gaussian kernels with positive bandwidths. The boundedness of the kernels also facilitates the subsequent asymptotic analysis. By Lemma~2 of \citet{zhang2026doubly}, under Assumption~\ref{assump:MMDCI},
\[
    X_t\indep Y_t\mid Z_t
    \quad\Longleftrightarrow\quad
    \mathrm{MMDCI}(P_{XYZ})=0
    \quad\Longleftrightarrow\quad
    \E{\Phi(O_t)}=0.
\]
Thus, testing conditional independence amounts to testing whether the stationary RKHS-valued process $\{\Phi(O_t)\}_{t\in\mathbb Z}$ has mean zero. Even under $H_0$, however, this process may exhibit serial dependence, which needs to be accounted for when constructing the test statistic.

To compute the test statistic without explicitly constructing elements of the RKHS, we express MMDCI in terms of inner products of centered kernel features, which can be approximated using kernel evaluations and samples from the conditional generators. Specifically, let $(X_t',Y_t',Z_t')$ be an independent copy of $(X_t,Y_t,Z_t)$, that is, an auxiliary draw from $P_{XYZ}$ rather than another observation along the same sample path. By the reproducing property,
\begin{align}
    &\mathrm{MMDCI}(P_{XYZ})
    =\E{U(X_t,X_t')V(Y_t,Y_t')\cK_Z(Z_t,Z_t')},
    \label{eq_mmdic2}\\
    &\mbox{where}\ \ U(X_t,X_t') =
    \big\langle \cK_X(X_t,\cdot)-g_X(Z_t),
    \cK_X(X_t',\cdot)-g_X(Z_t')\big\rangle_{\mh_X},\nonumber\\
    &\qquad \mbox{and}\ \ V(Y_t,Y_t') =
    \big\langle \cK_Y(Y_t,\cdot)-g_Y(Z_t),
    \cK_Y(Y_t',\cdot)-g_Y(Z_t')\big\rangle_{\mh_Y}.\nonumber
\end{align}
For notational simplicity, the dependence of $U$ and $V$ on $Z_t$ and $Z_t'$ is suppressed. This inner product representation will be used to construct a scalar time series from the RKHS-valued residual process, to which we subsequently apply self-normalization.

\subsection{Estimation using conditional generators}

To construct a sample analogue of the residual process $\{\Phi(O_t)\}_{t\in\mathbb Z}$, we need to estimate the conditional mean embeddings $g_X$ and $g_Y$. Rather than estimating them directly through nonparametric regression in RKHSs, we make use of the conditional generators introduced in the previous subsection. Specifically, $g_X(z)=\mathbb E_\kappa[\cK_X(G_X^*(\kappa,z),\cdot)]$ and $g_Y(z)=\mathbb E_\eta[\cK_Y(G_Y^*(\eta,z),\cdot)]$. Once the conditional generators are estimated, these expectations can be approximated by Monte Carlo averages. This estimation strategy follows that of \citet{zhang2026doubly} for i.i.d.\ data, but here the generators must be learned from temporally dependent observations.

To reduce the effect of using the same observations for generator estimation and test construction, we employ sample splitting with two contiguous folds, $\cJ^{(1)}=\cJ^{(-2)}=\{1,\ldots,n\}$ and $\cJ^{(2)}=\cJ^{(-1)}=\{n+1,\ldots,2n\}$. For each $s\in[2]$, we fit conditional generators $\wh G_X^s$ and $\wh G_Y^s$ using $\{(X_t,Z_t):t\in\cJ^{(-s)}\}$ and $\{(Y_t,Z_t):t\in\cJ^{(-s)}\}$, respectively, and use them to estimate the conditional mean embeddings on fold $\cJ^{(s)}$. The use of contiguous folds preserves the temporal structure within each fold, allowing us to apply self-normalization. Unlike in the i.i.d.\ setting, however, sample splitting does not ensure independence between the training and evaluation folds.

The proposed test is not restricted to a particular conditional generative learning method. In our numerical studies, we consider both engression and conditional diffusion models. Here we describe generator estimation using engression \citep{shen2025engression}, for which we develop convergence theory under temporal dependence in Section~\ref{sec:generator_converge}. Since the two conditional generators are estimated in the same way on either fold, we describe the procedure for estimating the conditional distribution of $S$ given $Z$, where $S\in\{X,Y\}$, using a generic training fold $\cJ$ of size $n$.

Let $\xi\sim P_{\xi}=\mathrm{Unif}([0,1]^{d_{\xi}})$ be a noise vector independent of the observed process, and denote by $P_G(\cdot\mid z)$ the distribution of $G(\xi,z)$ for a candidate generator $G$. Engression estimates the conditional distribution by minimizing the expected energy loss, where
\begin{equation}
    \label{eq:den-energy-loss}
    \ell_G(s,z)
    =\mathbb E\|s-G(\xi,z)\|_2
    -\frac12\mathbb E\|G(\xi,z)-G(\xi',z)\|_2,
\end{equation}
and $\xi'$ is an independent copy of $\xi$. To see why this loss identifies the conditional distribution, recall that the energy distance between two distributions $P$ and $Q$ is defined by $D_E^2(P,Q)=2\mathbb E\|A-B\|_2-\mathbb E\|A-A'\|_2-\mathbb E\|B-B'\|_2$, where $A,A'\sim P$ and $B,B'\sim Q$ are mutually independent. Up to an additive term independent of $G$, the expected loss $\mathbb E\,\ell_G(S_t,Z_t)$ equals the energy risk
\begin{equation}
    \label{eq:den-energy-risk}
    \mathcal E_S(G)
    =\frac12\int D_E^2\big\{P_{S\mid Z}(\cdot\mid z),
    P_G(\cdot\mid z)\big\}\,dP_Z(z),
\end{equation}
which vanishes if and only if $P_G(\cdot\mid z)=P_{S\mid Z}(\cdot\mid z)$ for $P_Z$-almost every $z$. Thus, by stationarity, the population learning objective remains the same as in the i.i.d.\ setting.

In practice, we approximate the expectations in \eqref{eq:den-energy-loss} using $m\geq2$ independent noise draws for each training observation. Let $\{\xi_{ta}:t\in\cJ,a\in[m]\}$ be i.i.d.\ copies of $\xi$, independent of the observed process. The empirical energy risk is given by
\begin{equation}
    \label{eq:den-empirical-loss}
    \wh R_S(G)
    =\frac1n\sum_{t\in\cJ}\left\{
    \frac1m\sum_{a=1}^m\|S_t-G(\xi_{ta},Z_t)\|_2
    -\frac1{2m(m-1)}
    \sum_{a\ne a'}\|G(\xi_{ta},Z_t)-G(\xi_{ta'},Z_t)\|_2
    \right\}.
\end{equation}
We parameterize $G$ using a fully connected ReLU network that takes the noise vector and the conditioning variable as inputs. The fitted generator $\wh G_S$ is an approximate minimizer of $\wh R_S$ over a network class $\mathcal G_S$, satisfying
\begin{equation}
    \label{eq:den-optimization}
    \wh R_S(\wh G_S)
    \leq\inf_{G\in\mathcal G_S}\wh R_S(G)+\delta_S,
\end{equation}
where $\delta_S\geq0$ denotes the optimization error. Applying this procedure with $\cJ=\cJ^{(-s)}$ yields $\wh G_X^s$ and $\wh G_Y^s$. The main difference from engression with i.i.d.\ training data is that the summands in \eqref{eq:den-empirical-loss} are now temporally dependent. Although the empirical risk remains unbiased for the expected energy loss for any fixed $G$ with integrable loss, its fluctuations around the expectation depend on the strength of temporal dependence, which in turn affects the convergence rates of the fitted generators.

Given the estimated generators, we approximate the conditional mean embeddings by Monte Carlo simulation. Let $\{(\kappa_t^{(m)},\eta_t^{(m)}):t\in[2n],m\in[M]\}$ be i.i.d.\ pairs of independent noise vectors drawn from $P_{\xi}$, independently of the observed process and the noise used for generator training. For each $t\in\cJ^{(s)}$, we generate $M$ samples from each estimated conditional distribution, denoted by $\wh X_t^{(m)}=\wh G_X^s(\kappa_t^{(m)},Z_t)$ and $\wh Y_t^{(m)}=\wh G_Y^s(\eta_t^{(m)},Z_t)$ for $m\in[M]$. The conditional mean embeddings are then estimated by
\[
    \wh g_X(Z_t)=\frac{1}{M}\sum_{m=1}^M\cK_X(\wh X_t^{(m)},\cdot),
    \qquad
    \wh g_Y(Z_t)=\frac{1}{M}\sum_{m=1}^M\cK_Y(\wh Y_t^{(m)},\cdot).
\]
For notational simplicity, we suppress the dependence of the estimated embeddings on the fold index and the Monte Carlo draws. Note that $m$ denotes the number of noise draws per training observation used to approximate the energy loss, whereas $M$ denotes the number of draws from each fitted conditional distribution used to approximate the conditional mean embeddings.

For the theoretical analysis, we introduce the true-generator counterparts $\wt g_X(Z_t)$ and $\wt g_Y(Z_t)$, defined in the same way but with $\wh X_t^{(m)}$ and $\wh Y_t^{(m)}$ replaced by $\wt X_t^{(m)}=G_X^*(\kappa_t^{(m)},Z_t)$ and $\wt Y_t^{(m)}=G_Y^*(\eta_t^{(m)},Z_t)$, respectively. Using the true generators with the same noise draws separates generator estimation error from Monte Carlo approximation error.

\subsection{Construction and calibration of the test statistic}

A natural approach to testing $H_0$ is to estimate the squared norm of $\E{\Phi(O_t)}$ by averaging inner products of the estimated residuals over pairs of observations within each fold, as in \citet{zhang2026doubly} for i.i.d.\ data. Under the null, their statistic behaves as a degenerate $U$-statistic whose limiting distribution, after scaling by the sample size, is a weighted sum of centered chi-squared random variables with unknown weights. For time series data, the limiting distribution of such a statistic also depends on the serial dependence of the residual process, and its calibration through a dependent wild bootstrap typically requires an additional bandwidth parameter \citep{chwialkowski2014wild}.

Following the projection approach of \citet{kim2024dimension,JMLR:v24:23-0248,ghoshal2026resampling}, we instead use the first fold to estimate a projection direction in the RKHS and the second fold to perform inference on the mean of the projected process. To motivate the choice of direction, let $\mu=\E{\Phi(O_t)}$ and note that $\E{\langle\mu,\Phi(O_t)\rangle_{\mh_0}}=\|\mu\|_{\mh_0}^2=\mathrm{MMDCI}(P_{XYZ})$. Thus, under an alternative, a sufficiently accurate estimate of $\mu$ provides a direction along which the projected process has a positive mean, whereas under the null, the process projected onto any fixed direction has mean zero.

Let $\wh\Phi_t$ and $\wt\Phi_t$ denote the residuals obtained by replacing $(g_X,g_Y)$ in $\Phi(O_t)$ with $(\wh g_X,\wh g_Y)$ and $(\wt g_X,\wt g_Y)$, respectively. Motivated by the above observation, we use the empirical mean $\wh P_n=n^{-1}\sum_{t=1}^n\wh\Phi_t$ of the estimated residuals on the first fold as the projection direction, with its true-generator counterpart given by $\wt P_n=n^{-1}\sum_{t=1}^n\wt\Phi_t$. For the second fold, write $\wh S_t=\wh\Phi_{n+t}$ and $\wt S_t=\wt\Phi_{n+t}$ for $t\in[n]$. Projecting these residuals onto the corresponding directions yields the scalar processes $\wh Q_t=\li\wh P_n,\wh S_t\ri_{\mh_0}$ and $\wt Q_t=\li\wt P_n,\wt S_t\ri_{\mh_0}$.

To account for serial dependence in the projected process, we construct our test statistic using the self-normalization approach of \citet{shao2010}:
\[
    \wh T_n=\frac{n^{-1/2}\sum_{t=1}^n\wh Q_t}{\sqrt{\wh V_n}},
    \qquad
    \wh V_n=\frac{1}{n^2}\sum_{t=1}^n
    \left\{\sum_{s=1}^t\wh Q_s-\frac{t}{n}\sum_{s=1}^n\wh Q_s\right\}^2.
\]
Here the self-normalizer $\wh V_n$ measures the variability of the partial sums of the projected observations after centering by their sample mean. For i.i.d.\ data, the projection-based tests of \citet{kim2024dimension,JMLR:v24:23-0248} use studentization to obtain a standard normal limiting distribution. In the presence of temporal dependence, however, the sample variance does not generally estimate the long-run variance. Rather than estimating the long-run variance directly, we use self-normalization to eliminate its effect on the limiting distribution. Although the self-normalizer is not itself a consistent estimator of the long-run variance, under a functional central limit theorem for a mean-zero scalar process, the numerator and denominator of the self-normalized statistic share the same unknown long-run standard deviation as a scaling factor, which cancels out in their ratio.

In our setting, the random projection direction, the estimated conditional mean embeddings, and the dependence between the two folds complicate this argument. Nevertheless, we show in Section~\ref{sec:asymptotic_theory} that under $H_0$ and suitable regularity conditions,
\begin{equation}
    \label{eq:sn_pivot}
    \wh T_n\xrightarrow{d}T^\dagger
    :=\frac{B(1)}
    {\left\{\int_0^1[B(s)-sB(1)]^2\,ds\right\}^{1/2}},
\end{equation}
where $B(\cdot)$ is a standard Brownian motion on $[0,1]$. Motivated by the choice of projection direction, we reject $H_0$ at asymptotic significance level $\gamma\in(0,1)$ if $\wh T_n>q_{1-\gamma}$, where $q_{1-\gamma}$ denotes the $100(1-\gamma)$\% quantile of $T^\dagger$. By the symmetry of $T^\dagger$, for $\gamma<1/2$, $q_{1-\gamma}$ is the square root of the $100(1-2\gamma)$\% quantile of $(T^\dagger)^2$, whose critical values are tabulated in \citet{lobato2001}.

Although the statistic is formulated in terms of RKHS-valued quantities, its computation requires only kernel evaluations. Using the inner product representation in \eqref{eq_mmdic2} and the Monte Carlo estimates of the conditional mean embeddings, we obtain
\begin{align*}
    &\wh Q_t=\frac{1}{n}\sum_{k=1}^n
    \widehat U(X_k,X_{n+t})\widehat V(Y_k,Y_{n+t})
    \cK_Z(Z_k,Z_{n+t}),\\
    &\mbox{where}\quad \widehat U(X_k,X_\ell)
    =\cK_X(X_k,X_\ell)
    -\frac{1}{M}\sum_{m=1}^M
    \left\{\cK_X(X_k,\wh X_\ell^{(m)})
    +\cK_X(X_\ell,\wh X_k^{(m)})\right\}\\
    &\hspace{3cm}+\frac{1}{M^2}\sum_{m_1,m_2=1}^M
    \cK_X(\wh X_k^{(m_1)},\wh X_\ell^{(m_2)}),
\end{align*}
and $\widehat V(Y_k,Y_\ell)$ is defined analogously by replacing $X$ with $Y$. The quantities $\widehat U$ and $\widehat V$ are the empirical counterparts of $U$ and $V$ in \eqref{eq_mmdic2}. Substituting the expression for $\wh Q_t$ into the definition of $\wh T_n$ yields
\[
    \wh T_n=\frac{1}{n^{3/2}\sqrt{\wh V_n}}
    \sum_{k=1}^n\sum_{\ell=n+1}^{2n}
    \widehat U(X_k,X_\ell)\widehat V(Y_k,Y_\ell)\cK_Z(Z_k,Z_\ell).
\]
Once the projected series $\{\wh Q_t\}_{t=1}^n$ is available, the self-normalizer $\wh V_n$ can be computed in $O(n)$ operations using cumulative sums.

Unlike the quadratic statistic of \citet{zhang2026doubly}, our statistic pairs observations across folds rather than within each fold, making its numerator linear in the second-fold residuals for a given projection direction. This allows us to derive its limiting distribution through a functional central limit theorem rather than the limit theory for degenerate $U$-statistics. Sample splitting and self-normalization simplify test calibration but may come at a cost in power. In particular, self-normalized tests often exhibit more accurate size but lower power than tests based on consistent long-run variance estimators \citep{shao2015self}. Moreover, because the self-normalizer depends on the entire partial-sum process, our analysis requires control of the effects of estimating the conditional mean embeddings uniformly over partial sums. Together with the dependence between the training and evaluation folds, this introduces additional technical difficulties that we address in the next section through coupling and a maximal inequality under mixing conditions (Lemma~3).

\section{Asymptotic Validity and Local Power}
\label{sec:asymptotic_theory}

We study the asymptotic distribution of the proposed test statistic under the null hypothesis and characterize its power against local alternatives. Our analysis proceeds by comparing the feasible statistic $\wh T_n$ with an oracle statistic $T_n$ based on the true conditional mean embeddings. Recall that $\Phi_t=\Phi(O_t)$ is the RKHS-valued residual process defined in Section~\ref{sec: method}. The oracle projection direction and second-fold residuals are given by $P_n=n^{-1}\sum_{t=1}^n\Phi_t$ and $S_t=\Phi_{n+t}$, respectively. Let $Q_t=\li P_n,S_t\ri_{\mh_0}$ for $t\in[n]$. The oracle statistic replaces the estimated projected series $\{\wh Q_t\}_{t=1}^n$ by $\{Q_t\}_{t=1}^n$:
\[
    T_n=\frac{n^{-1/2}\sum_{t=1}^n Q_t}{\sqrt{V_n}},
    \qquad
    V_n=n^{-2}\sum_{t=1}^n
    \left\{\sum_{s=1}^t Q_s-\frac{t}{n}\sum_{s=1}^n Q_s\right\}^2.
\]
The main difficulty is to establish the asymptotic equivalence of $\wh T_n$ and $T_n$ while accounting for the temporal dependence between the observations used to train the generators and those used to evaluate them.

\subsection{Asymptotic null distribution}

We first introduce the conditions on temporal dependence and the accuracy of the estimated conditional mean embeddings. To quantify temporal dependence, we use $\beta$-mixing, also known as absolute regularity; see \citet{bradley2005basic} for a review of mixing conditions. For two $\sigma$-fields $\mathcal A$ and $\mathcal B$, the $\beta$-mixing coefficient is defined as
\[
    \beta(\mathcal A,\mathcal B)
    =\frac12\sup\sum_{i=1}^{I}\sum_{j=1}^{J}
    \big|\mathbb P(A_i\cap B_j)-\mathbb P(A_i)\mathbb P(B_j)\big|,
\]
where the supremum is taken over all finite measurable partitions $\{A_1,\ldots,A_I\}\subseteq\mathcal A$ and $\{B_1,\ldots,B_J\}\subseteq\mathcal B$ of the sample space. For the strictly stationary process $\{O_t\}_{t\in\mathbb Z}$, let $\beta_k=\beta\big(\sigma(O_t:t\leq0),\sigma(O_t:t\geq k)\big)$ for $k\geq0$. The process is called $\beta$-mixing if $\beta_k\to0$ as $k\to\infty$. For independent observations, $\beta_k=0$ for every $k\geq1$; a faster decay of $\beta_k$ corresponds to weaker temporal dependence.

\begin{assumption}[$\beta$-mixing]
    \label{assump:mixing}
    The strictly stationary process $\{O_t\}_{t\in\mathbb Z}$ is $\beta$-mixing with mixing coefficients satisfying $\beta_k=O(k^{-\nu})$ for some $\nu>1$.
\end{assumption}

Since the strong mixing coefficients $\alpha(k)$ satisfy
$2\alpha(k)\leq\beta_k$ \citep{bradley2005basic}, every
$\beta$-mixing process is also strongly mixing.
We use $\beta$-mixing because it allows us to construct independent
couplings of temporally dependent blocks of observations
(see Lemma~12), which are central to our analysis
of nuisance estimation errors under temporal dependence.

Our next assumption concerns the estimation accuracy of the conditional mean embeddings, including both the error in fitting the conditional generators and the Monte Carlo approximation error.

\begin{assumption}[Convergence rates of conditional mean embeddings]
    \label{assump:generator_rate}
    Let $Z^\circ\sim P_Z$ be independent of the training data and all auxiliary randomness used to construct the estimated conditional mean embeddings. There exist constants $\alpha_1,\alpha_2>0$ with $\alpha_1+\alpha_2>1/2$ such that, as $n\to\infty$,
    \[
        \mathbb E\|\wh g_X(Z^\circ)-g_X(Z^\circ)\|_{\mh_X}^2
        =O(n^{-2\alpha_1}),\qquad
        \mathbb E\|\wh g_Y(Z^\circ)-g_Y(Z^\circ)\|_{\mh_Y}^2
        =O(n^{-2\alpha_2}).
    \]
    These rates hold for the conditional mean embeddings constructed using the generators fitted on either training fold.
\end{assumption}

The condition $\alpha_1+\alpha_2>1/2$ in Assumption~\ref{assump:generator_rate} reflects the double robustness property of the proposed test: slower estimation of one conditional mean embedding can be compensated for by faster estimation of the other. As in the doubly robust conditional independence tests for i.i.d.\ data \citep{shi2021double,zhang2026doubly}, both conditional mean embeddings can be estimated at nonparametric rates, provided that the product of their root mean squared estimation errors is of order $o(n^{-1/2})$ and each error converges to zero at a polynomial rate. This property is particularly desirable in time series applications, where $Z_t$ may contain several lagged variables, making nonparametric estimation of conditional distributions difficult. For example, $\alpha_1,\alpha_2>1/4$ is sufficient. In contrast, if only the kernel feature of $X_t$ were residualized, the estimation error of $g_X$ could introduce a first-order bias of order $n^{1/2-\alpha_1}$ in the root-$n$ scaled mean of the residual process, which is generally not negligible at nonparametric estimation rates.

Compared with the i.i.d.\ setting, temporal dependence introduces two additional difficulties. First, since the conditional generators are trained on dependent observations, existing risk bounds for engression with i.i.d.\ data \citep{ChaiFanGu2026} are not directly applicable. In Section~\ref{sec:generator_converge}, we establish energy-risk bounds using a blocking and coupling argument for $\beta$-mixing sequences and derive explicit sufficient conditions for Assumption~\ref{assump:generator_rate} under compositional smoothness and kernel compatibility conditions. The resulting convergence rates depend on the mixing exponent $\nu$. Second, Assumption~\ref{assump:generator_rate} measures estimation errors at an independent evaluation point $Z^\circ$. While sample splitting ensures independence between the training and evaluation folds in the i.i.d.\ setting, this is no longer the case for time series data. Our proof of Theorem~\ref{thm:feasible_oracle_rate} uses a coupling argument to control the estimation errors on the dependent evaluation fold.

To derive the limiting distribution of the oracle statistic $T_n$, we impose a functional central limit theorem (FCLT) on the residual process $\{\Phi_t\}_{t\in\mathbb Z}$.

\begin{assumption}[Functional central limit theorem under the null]
    \label{assump:fclt_null}
    Under $H_0$, we have
    \[
        \left(\frac{1}{\sqrt n}\sum_{t=1}^{\lfloor nr\rfloor}\Phi_t\right)_{r\in[0,2]}
        \Rightarrow
        \big(W_\Gamma(r)\big)_{r\in[0,2]}
        \quad\mbox{in }D_{\mh_0}[0,2],
    \]
    where $W_\Gamma$ is an $\mh_0$-valued Brownian motion with long-run covariance operator $\Gamma:\mh_0\to\mh_0$ defined by
    \[
        \langle\Gamma u,v\rangle_{\mh_0}
        =\sum_{j=-\infty}^{\infty}
        \mathbb E\big[\langle\Phi_0,u\rangle_{\mh_0}
        \langle\Phi_j,v\rangle_{\mh_0}\big],
        \qquad u,v\in\mh_0.
    \]
    The operator $\Gamma$ is nonzero, nonnegative, self-adjoint, and trace-class.
\end{assumption}

Functional central limit theorems for dependent Hilbert space-valued processes have been extensively studied; see, for example, \citet{chen1998central,sharipov2016sequential,ghoshal2026resampling}. In particular, Proposition~1 of \citet{ghoshal2026resampling} establishes an FCLT for the kernel feature map $\mathcal K(W_t,\cdot)$ of a stationary, strongly mixing process under the moment condition $\E{\mathcal K(W_t,W_t)^{1+\delta/2}}<\infty$ and the mixing condition $\sum_{k\geq1}\alpha(k)^{\delta/(2+\delta)}<\infty$ for some $\delta>0$. In our setting, the residual map $\Phi$ induces a positive-definite kernel $\mathcal K_\Phi(O_i,O_j)=\langle\Phi_i,\Phi_j\rangle_{\mh_0}$. The boundedness of the kernels in Assumption~\ref{assump:MMDCI} ensures the required moment condition, while Assumption~\ref{assump:mixing} ensures the mixing condition for sufficiently large $\delta$. Thus, the FCLT in Assumption~\ref{assump:fclt_null} follows from these two assumptions, and the only additional requirement is the nondegeneracy condition $\Gamma\neq0$.

We nevertheless state the FCLT as a separate assumption, as in \citet{lobato2001,ghoshal2026resampling}, because it plays a different role from the mixing condition. The FCLT determines the limiting distribution of the oracle statistic, whereas the $\beta$-mixing condition is used to control the errors arising from estimating the conditional mean embeddings. The oracle limiting null distribution therefore remains valid under other forms of temporal dependence for which an FCLT is available and $\Gamma\neq0$. This separate formulation also facilitates the analysis under local alternatives, where an FCLT for a triangular array requires additional conditions.

The following theorem establishes the asymptotic equivalence of the feasible and oracle statistics and quantifies the effects of generator estimation and temporal dependence on their difference.

\begin{theorem}
    \label{thm:feasible_oracle_rate}
    Suppose Assumptions~\ref{assump:MMDCI}, \ref{assump:mixing},
    \ref{assump:generator_rate}, and \ref{assump:fclt_null} hold.
    Then, under $H_0$, as $n\to\infty$,
    \begin{align}
        &\wh T_n-T_n=O_P(\rho_n)=o_P(1),
        \label{eq:feasible_oracle_rate}\\
        &\mbox{where}\quad
        \rho_n=
        \left\{n^{-\alpha_1(1-1/\nu)}
        +n^{-\alpha_2(1-1/\nu)}\right\}(\log n)^{3/2}
        +n^{1/2-(\alpha_1+\alpha_2)}
        +\frac{\log n}{\sqrt n}.
        \nonumber
    \end{align}
    Furthermore, $T_n\xrightarrow{d}T^\dagger$ and
    $\wh T_n\xrightarrow{d}T^\dagger$, where $T^\dagger$ is defined
    in \eqref{eq:sn_pivot}.
\end{theorem}

The proof is deferred to Appendix~C.1. The first two terms of $\rho_n$ arise from the individual errors in estimating the two conditional mean embeddings. The factor $1-1/\nu$ in their exponents and the logarithmic factors arise from covariance bounds and maximal inequalities under polynomial $\beta$-mixing. A larger mixing exponent $\nu$, corresponding to faster decay of the mixing coefficients, leads to faster decay of these terms. The third term arises from the interaction between the two estimation errors and explains the condition $\alpha_1+\alpha_2>1/2$ in Assumption~\ref{assump:generator_rate}. The final term bounds the contribution of a boundary block of length $\lceil\log n\rceil$ separated off in the coupling argument. This separation is used only in the proof and does not require discarding observations in practice.

An important implication of Theorem~\ref{thm:feasible_oracle_rate} is that, although temporal dependence affects the rate of the feasible--oracle approximation, the condition on the product of the two embedding estimation errors remains the same as in the i.i.d.\ setting. Moreover, while the long-run covariance operator $\Gamma$ governs the limiting behavior of the residual process, it does not appear in the limiting distribution of the self-normalized statistic. Consequently, the proposed test can be calibrated using fixed asymptotic critical values without long-run covariance estimation or resampling.

\subsection{Power under local alternatives}

Having established the asymptotic validity of the proposed test under the null, we now investigate its ability to detect departures from conditional independence. Let $\{(X_t^0,Y_t^0,Z_t^0)\}_{t\in\mathbb Z}$ be a strictly stationary time series satisfying $X_t^0\indep Y_t^0\mid Z_t^0$. Following \citet{zhang2026doubly}, we consider a sequence of alternatives under which the process $\{(Y_t^0,Z_t^0)\}_{t\in\mathbb Z}$ remains unchanged and only $X$ is perturbed. Specifically, the observations $\{(X_{n,t}^A,Y_t^0,Z_t^0)\}_{t\in\mathbb Z}$ form a triangular array that is strictly stationary within each row. We characterize the departure from conditional independence through the conditional mean embedding of $X_{n,t}^A$ given $(Y_t^0,Z_t^0)$:
\[
    H_{1n}:\quad
    \mathbb E\left[\cK_X(X_{n,t}^A,\cdot)\mid Y_t^0,Z_t^0\right]
    =g_X^0(Z_t^0)+n^{-\alpha}\mathcal G(Y_t^0,Z_t^0),
\]
where $\alpha\geq0$, $g_X^0(z)=\mathbb E[\cK_X(X_t^0,\cdot)\mid Z_t^0=z]$ is the conditional mean embedding under the null, and $\mathcal G:\mathbb R^{d_Y}\times\mathbb R^{d_Z}\to\mh_X$ is a fixed, nondegenerate square-integrable mapping. The mapping $\mathcal G$ specifies the direction of the perturbation, while $n^{-\alpha}$ controls its magnitude. Larger values of $\alpha$ correspond to alternatives that approach the null more rapidly and are therefore more difficult to detect.

Under $H_{1n}$, the oracle residual process $\{\Phi_t\}$ and the oracle statistic $T_n$ are defined as before, with $g_X$ and $g_Y$ being the true conditional mean embeddings under the alternative. Specifically, Lemma~4 shows that $\mathbb E[\Phi_t]=n^{-\alpha}\Delta_{\mathcal G}$, where
\[
    \Delta_{\mathcal G}
    =\mathbb E\left[
    \mathcal G(Y_t^0,Z_t^0)
    \otimes
    \big\{\cK_Y(Y_t^0,\cdot)-g_Y(Z_t^0)\big\}
    \otimes\cK_Z(Z_t^0,\cdot)
    \right]
\]
does not depend on $n$. Thus, when $\Delta_{\mathcal G}\neq0$, the departure from conditional independence is reflected in a mean shift of order $n^{-\alpha}$ in the residual process. To characterize the behavior of the test statistic in the presence of this mean shift, we impose an FCLT on the centered residual process.

\begin{assumption}[Functional central limit theorem under local alternatives]
    \label{assump:fclt_alternative}
    Under the sequence of alternatives $\{H_{1n}\}_{n\geq1}$, we have
    \[
        \left(\frac{1}{\sqrt n}\sum_{t=1}^{\lfloor nr\rfloor}
        (\Phi_t-\mathbb E[\Phi_t])\right)_{r\in[0,2]}
        \Rightarrow
        \big(W_\Gamma(r)\big)_{r\in[0,2]}
        \quad\mbox{in }D_{\mh_0}[0,2],
    \]
    where $W_\Gamma$ is an $\mh_0$-valued Brownian motion with a nonzero, nonnegative, self-adjoint, trace-class covariance operator $\Gamma$. In addition, $\langle\Gamma\Delta_{\mathcal G},\Delta_{\mathcal G}\rangle_{\mh_0}>0$.
\end{assumption}

Unlike in the null case, the distribution of the observed process now changes with $n$, so an FCLT for a single stationary process is no longer sufficient. Proposition~2 of \citet{ghoshal2026resampling} provides sufficient conditions for an FCLT in this triangular-array setting. In particular, boundedness of the kernels and a uniform bound on the mixing coefficients ensure the required moment and mixing conditions, while additional conditions on uniform integrability and convergence of the partial-sum variance are needed. The final condition in Assumption~\ref{assump:fclt_alternative} ensures that the long-run variance of the residual process along the direction of the mean shift is positive.

The following theorem characterizes the asymptotic behavior of the proposed test statistic in three regimes, according to the magnitude of the mean shift relative to the sampling fluctuations of the residual process.

\begin{theorem}
    \label{thm:local_asymptotics}
    Suppose Assumption~\ref{assump:fclt_alternative} holds and $\|\Delta_{\mathcal G}\|_{\mh_0}>0$. Assume that the kernels are uniformly bounded as in Assumption~\ref{assump:MMDCI}, and that the mixing and generator convergence conditions in Assumptions~\ref{assump:mixing} and \ref{assump:generator_rate} hold uniformly in $n$ under the sequence of alternatives $\{H_{1n}\}_{n\geq1}$ for both folds. Let $W_1=W_\Gamma(1)$ and $W_2(r)=W_\Gamma(1+r)-W_\Gamma(1)$, which are independent. Then, as $n\to\infty$:
    \begin{enumerate}[(i)]
        \item If $\alpha>1/2$, then $\wh T_n=T_n+o_P(1)\Rightarrow T^\dagger$.

        \item If $\alpha=1/2$, then
        \[
            \wh T_n=T_n+o_P(1)\Rightarrow T_{\mathcal G}
            :=\frac{\langle W_1+\Delta_{\mathcal G},
            W_2(1)+\Delta_{\mathcal G}\rangle_{\mh_0}}
            {\left\{\int_0^1
            \langle W_1+\Delta_{\mathcal G},
            W_2(r)-rW_2(1)\rangle_{\mh_0}^2\,dr
            \right\}^{1/2}}.
        \]
        Moreover, at significance level $\gamma\in(0,1/2)$, the limiting rejection probability satisfies
        \[
            \lim_{n\to\infty}
            \mathbb P_{H_{1n}}(\wh T_n>q_{1-\gamma})
            =\mathbb P(T_{\mathcal G}>q_{1-\gamma})
            \in(\gamma,1).
        \]

        \item If $0\leq\alpha<1/2$, then
        \[
            \frac{\wh T_n}{n^{1/2-\alpha}}
            =\frac{T_n}{n^{1/2-\alpha}}+o_P(1)
            \Rightarrow V_{\mathcal G}
            :=\frac{\|\Delta_{\mathcal G}\|_{\mh_0}^2}
            {\left\{\int_0^1
            \langle\Delta_{\mathcal G},
            W_2(r)-rW_2(1)\rangle_{\mh_0}^2\,dr
            \right\}^{1/2}}>0\quad\mbox{a.s.}
        \]
    \end{enumerate}
\end{theorem}

Theorem~\ref{thm:local_asymptotics} characterizes the ability of the proposed test to detect local alternatives of order $n^{-1/2}$. For alternatives that approach the null faster than this rate ($\alpha>1/2$), the mean shift is asymptotically negligible relative to the sampling fluctuations, and the limiting rejection probability equals the significance level. At the rate $n^{-1/2}$, the mean shift and the sampling fluctuations are of the same order, and the limiting distribution depends on both the direction of departure $\Delta_{\mathcal G}$ and the long-run covariance operator $\Gamma$. For larger departures from the null ($0\leq\alpha<1/2$), the mean shift dominates the sampling fluctuations, so that the test statistic diverges to $+\infty$ in probability and the test is consistent.

These results also clarify the role of temporal dependence in the power of the proposed test. While the mixing exponent $\nu$ affects the rate of the feasible--oracle approximation and the long-run covariance operator $\Gamma$ affects the local limiting distribution, temporal dependence does not change the $n^{-1/2}$ scale at which the mean shift becomes comparable to the sampling fluctuations. The uniform generator convergence conditions required under local alternatives can be verified using the results in Section~\ref{sec:generator_converge}, provided that the corresponding conditions hold with constants independent of $n$.

\section{Energy-Risk Bounds and Conditional Mean Embedding Rates}
\label{sec:generator_converge}

\setcounter{assumption}{0}
\renewcommand{\theassumption}{B\arabic{assumption}}

In this section, we provide sufficient conditions for the convergence rates of the conditional mean embeddings in Assumption~\ref{assump:generator_rate} when the conditional generators are trained by engression. We first extend the energy-risk bounds for engression with i.i.d.\ data \citep{ChaiFanGu2026,ChenGuoShen2026} to temporally dependent observations. Under a hierarchical compositional structure for the true conditional generators, we then derive explicit convergence rates and translate the energy-risk bounds into bounds on the conditional mean embedding errors through a spectral condition on the kernels. Proofs are given in Sections~C.3 and C.4 of the supplement. Throughout this section, $S\in\{X,Y\}$, and $C$ denotes a positive constant independent of $n$ that may change from line to line.

\subsection{Energy-risk bounds under temporal dependence}
\label{subsec:generator_bound}

Recall from Section~\ref{sec: method} that the conditional generator $\wh G_S$ is obtained by approximately minimizing the empirical risk $\wh R_S$ in \eqref{eq:den-empirical-loss}, with optimization error $\delta_S$ as specified in \eqref{eq:den-optimization}. Since the two training folds have the same distribution by stationarity, it suffices to study the generator trained on $\{(S_t,Z_t)\}_{t=1}^n$. Our first objective is to bound the expected energy risk $\mathbb E\,\mathcal E_S(\wh G_S)$, accounting for both the temporal dependence of the training observations and the Monte Carlo approximation of the training objective.

Following \citet{ChaiFanGu2026}, we parameterize the conditional generator using fully connected ReLU networks with $L_S$ hidden layers of width $N_S$. Given a noise realization $u\in[0,1]^{d_\xi}$ and a conditioning variable $z$, let $h_0(u,z)=(u^\top,z^\top)^\top$ and $h_k(u,z)=\sigma\{W_kh_{k-1}(u,z)+b_k\}$ for $k\in[L_S]$. We consider the network class
\begin{equation}
    \label{eq:den-network-class}
    \mathcal G_S=\big\{G_\theta:\|\theta\|_\infty\leq B_S\big\},
    \qquad
    G_\theta(u,z)=T_A\{W_{L_S+1}h_{L_S}(u,z)+b_{L_S+1}\}.
\end{equation}
Here $\sigma(x)=\max(x,0)$ is applied entrywise, $\theta$ collects all weight matrices $W_k$ and bias vectors $b_k$, $\|\theta\|_\infty$ denotes their largest absolute entry, and $T_A$ truncates each output coordinate to $[-A,A]$ for a fixed $A\geq1$. The parameter bound $B_S$ controls the covering number of $\mathcal G_S$, while output truncation ensures that the difference between the losses of any two networks is uniformly bounded, even when $S_t$ is unbounded. The network width $N_S$, depth $L_S$, and parameter bound $B_S$ may grow with $n$ but are deterministic.

\begin{assumption}[Tail conditions and network complexity]
    \label{ass:den-regularity}
    \begin{enumerate}[(i)]
        \item There exist constants $C_Z,c_Z>0$ such that $\mathbb P(\|Z_t\|_\infty>r)\leq C_Z\exp(-c_Zr^2)$ for all $r\geq1$, and $\mathbb E\|S_t\|_2<\infty$.
        \item $L_S\geq1$, $N_S\geq\max(d_\xi+d_Z,d_S,2)$, $B_S\geq1$, and $\log(B_S+1)+\log(N_SL_S+1)\leq c_0\log(en)$ for a constant $c_0<\infty$.
    \end{enumerate}
\end{assumption}

Assumption~\ref{ass:den-regularity}(i) allows both the conditioning variable and the response to be unbounded: $Z_t$ is assumed to have sub-Gaussian tails, while $S_t$ only needs a finite first moment for the energy loss to be well defined. Assumption~\ref{ass:den-regularity}(ii) allows the network dimensions and parameter bound to grow at polynomial rates in $n$, as is common in the analysis of deep ReLU networks \citep{ChaiFanGu2026}.

Let $A_S=\inf_{G\in\mathcal G_S}\mathcal E_S(G)$ denote the approximation error, which measures how well the true conditional distribution can be approximated by generators in $\mathcal G_S$, and let $v_S=(N_SL_S)^2$ measure the complexity of the network class. The following theorem gives an energy-risk bound that explicitly accounts for the strength of temporal dependence through the mixing exponent $\nu$ in Assumption~\ref{assump:mixing}.

\begin{theorem}
    \label{thm:generator-risk}
    Suppose Assumptions~\ref{assump:mixing} and \ref{ass:den-regularity} hold. Then, for all $n\geq1$ and $m\geq2$,
    \begin{equation}
        \label{eq:generator-risk}
        \mathbb E\,\mathcal E_S(\wh G_S)
        \leq C\left[
        A_S
        +\left\{\frac{v_S\log(en)}{n}\right\}^{\nu/(\nu+1)}
        +\left\{\frac{v_S\log(enm)}{nm}\right\}^{1/2}
        +\delta_S
        \right].
    \end{equation}
\end{theorem}

The four terms in \eqref{eq:generator-risk} correspond to the network approximation error, the statistical error from fitting the generator to $n$ observations, the Monte Carlo error from using $m$ noise draws per training observation, and the optimization error, respectively. These four components also appear in the energy-risk bound for i.i.d.\ data in \citet{ChaiFanGu2026}, where the statistical error is of order $v_S\log(en)/n$. The main difference in our setting is that the summands of $\wh R_S$ are temporally dependent. Under $\beta$-mixing, we couple blocks of consecutive observations with independent blocks and balance the block length against the coupling error, yielding the exponent $\nu/(\nu+1)$ in the statistical error. As the mixing exponent $\nu$ increases, this exponent approaches one, recovering the corresponding rate for independent observations. In contrast, the Monte Carlo term retains the same form as in the i.i.d.\ setting because the noise draws used to approximate the training objective are independent across observations.

\subsection{Explicit convergence rates under compositional structure}
\label{subsec:generator_rate}

Theorem~\ref{thm:generator-risk} applies to a general class of ReLU networks, with the approximation error $A_S$ depending on the underlying conditional distribution. To obtain explicit convergence rates, we consider conditional generators that can be represented as compositions of smooth functions of relatively few variables. Such a structure allows deep neural networks to achieve approximation rates that depend on the smoothness and input dimensions of the constituent functions rather than the ambient input dimension, thereby mitigating the curse of dimensionality.

We first recall the definitions of smooth functions and hierarchical composition models used in \citet{ChaiFanGu2026}. Let $\beta=r+s$ for a nonnegative integer $r$ and $0<s\leq1$. A function $f:\mathbb R^d\to\mathbb R$ is called $(\beta,C)$-smooth if, for every multi-index $\bm\alpha\in\mathbb N_0^d$ with $|\bm\alpha|=r$, the partial derivative $D^{\bm\alpha}f$ exists and satisfies
\[
    |D^{\bm\alpha}f(x)-D^{\bm\alpha}f(x')|
    \leq C\|x-x'\|_2^s,\qquad x,x'\in\mathbb R^d.
\]
Following \citet{kohler2021rate}, for positive integers $d$ and $l$, a constant $C>0$, and a set $\mathcal P\subseteq[1,\infty)\times\mathbb N^+$, the hierarchical composition class $\mathcal H(d,l,\mathcal P)$ is defined recursively. Let $\mathcal H(d,0,\mathcal P)=\{h(x)=x_j:j\in[d]\}$, and for each $l\geq1$,
\begin{align*}
    \mathcal H(d,l,\mathcal P)=\big\{
    &h:\mathbb R^d\to\mathbb R:
    h(x)=g(f_1(x),\ldots,f_t(x)),\
    f_i\in\mathcal H(d,l-1,\mathcal P),\ i\in[t],\\
    &\mbox{where }g:\mathbb R^t\to\mathbb R
    \mbox{ is }(\beta,C)\mbox{-smooth for some }(\beta,t)\in\mathcal P
    \big\}.
\end{align*}
Here $l$ is the number of levels of composition, and $\mathcal P$ specifies the possible combinations of smoothness and input dimension of the constituent functions. The approximation rate for functions in this class is governed by the dimension-adjusted degree of smoothness $\gamma^\star=\min_{(\beta,t)\in\mathcal P}\beta/t$ \citep{fan2024factor}.

\begin{assumption}[Compositional structure of conditional generators]
    \label{ass:att-structure}
    \begin{enumerate}[(i)]
        \item For some constants $R_Z,A\geq1$, $Z_t\in[-R_Z,R_Z]^{d_Z}$ and $S_t\in[-A,A]^{d_S}$ almost surely. There exists a measurable generator $G_S^0:\mathbb R^{d_\xi+d_Z}\to[-A,A]^{d_S}$ that vanishes outside $[-R_G,R_G]^{d_\xi+d_Z}$ for some $R_G>R_Z$ and satisfies $G_S^0(\xi,z)\sim P_{S\mid Z}(\cdot\mid z)$ for $P_Z$-almost every $z$.

        \item Each coordinate of $G_S^0$ belongs to a hierarchical composition class $\mathcal H(d_\xi+d_Z,l,\mathcal P)$, where $l\geq1$ and the finite set $\mathcal P$ are independent of $n$ but may vary across coordinates. Let $\gamma_S$ be the minimum dimension-adjusted smoothness $\gamma^\star$ across all coordinates.

        \item For $P_Z$-almost every $z$, the conditional distribution $P_{S\mid Z}(\cdot\mid z)$ has a density uniformly bounded by $M_S<\infty$.
    \end{enumerate}
\end{assumption}

Unlike \citet{ChaiFanGu2026}, who impose such a structure on conditional quantile functions, we impose it directly on the joint conditional generator $G_S^0$. This formulation accommodates multivariate responses, for which marginal conditional quantile functions do not characterize the joint conditional distribution. For a scalar response, the conditional quantile function itself provides a generator when the noise is uniform on $[0,1]$. Assumption~\ref{ass:att-structure}(iii) is used only to ensure that the conditional distribution function of $\theta^\top S_t$ given $Z_t=z$ is Lipschitz continuous uniformly in $z$ and unit vectors $\theta$ (Lemma~9); our results remain valid under this weaker condition.

By balancing the network approximation and statistical errors in Theorem~\ref{thm:generator-risk}, we obtain the following explicit convergence rate, together with the corresponding choices of network architecture and training noise budget.

\begin{corollary}
    \label{prop:att-energy-rate}
    Suppose Assumptions~\ref{assump:mixing}, \ref{ass:den-regularity}, and \ref{ass:att-structure} hold. Set the network parameters to $L_S=L_0$, $B_S=N_S^{\kappa_0}$, and
    \begin{equation}
        \label{eq:att-network-sequence}
        N_S=\left\lceil C_0
        \left\{\frac{n}{\log(en)}\right\}^{\zeta_S/(4\gamma_S)}
        \right\rceil,
        \qquad
        \mbox{where}\quad
        \zeta_S=\frac{2\gamma_S\nu}{2\gamma_S(\nu+1)+\nu},
    \end{equation}
    with the integer $L_0$ depending only on the compositional structure in Assumption~\ref{ass:att-structure}(ii) and sufficiently large constants $C_0$ and $\kappa_0$. Suppose also that $\delta_S=O[\{\log(en)/n\}^{\zeta_S}]$, $\log m=O(\log n)$, and $m\gtrsim\{n/\log(en)\}^{\zeta_S(\nu-1)/\nu}$. Then, for all sufficiently large $n$,
    \begin{equation}
        \label{eq:att-energy-rate}
        \mathbb E\,\mathcal E_S(\wh G_S)
        \leq C\left\{\frac{\log(en)}{n}\right\}^{\zeta_S}.
    \end{equation}
\end{corollary}

Corollary~\ref{prop:att-energy-rate} shows how the convergence rate depends on both the dimension-adjusted smoothness $\gamma_S$ of the true generator and the mixing exponent $\nu$. For i.i.d.\ data, the corresponding exponent in \citet{ChaiFanGu2026} is $2\gamma_S/(2\gamma_S+1)$. Under temporal dependence, the exponent $\zeta_S$ is smaller and increases to its i.i.d.\ counterpart as $\nu\to\infty$. The conditions on $m$ and $\delta_S$ ensure that the Monte Carlo and optimization errors do not dominate the approximation and statistical errors.

\subsection{From energy risk to conditional mean embedding error}

While Corollary~\ref{prop:att-energy-rate} establishes convergence of the fitted conditional distributions in energy distance, Assumption~\ref{assump:generator_rate} concerns the estimation errors of the conditional mean embeddings with respect to the kernels $\cK_X$ and $\cK_Y$. The connection between these two quantities can be understood through their spectral representations. Both the squared energy distance and the squared MMD can be expressed as weighted integrals of the squared difference between the characteristic functions of two distributions. For the energy distance in $\mathbb R^{d_S}$, the weight is proportional to $\|\omega\|_2^{-(d_S+1)}$, whereas for a translation-invariant kernel, the weight is given by its spectral density. Thus, if the latter is bounded by a constant multiple of the former, control of the energy distance also yields control of the MMD.

\begin{assumption}[Kernel spectral condition]
    \label{ass:att-kernel}
    For $S\in\{X,Y\}$, the kernel admits the representation
    \[
        \cK_S(s,s')
        =\int_{\mathbb R^{d_S}}
        \cos\{\omega^\top(s-s')\}\,q_S(\omega)\,d\omega,
    \]
    where $q_S$ is nonnegative, even, and integrable, and $\operatorname*{ess\,sup}_{\omega\neq0}\|\omega\|_2^{d_S+1}q_S(\omega)<\infty$.
\end{assumption}

Under Assumption~\ref{ass:att-kernel}, the squared MMD with respect to $\cK_S$ is bounded by a constant multiple of the squared energy distance (Lemma~11). In particular, Gaussian kernels with fixed positive bandwidths satisfy this assumption because their spectral densities decay exponentially in $\|\omega\|_2^2$.

Recall that the estimated conditional mean embedding $\wh g_S(z)$ is obtained by averaging the kernel features of $M$ samples drawn from the fitted conditional distribution. Its estimation error therefore consists of two components: the discrepancy between the conditional mean embeddings of the fitted and true conditional distributions, and the Monte Carlo error from approximating the former using finitely many generated samples. Under Assumption~\ref{ass:att-kernel}, the first component can be controlled by the energy-risk bound in Corollary~\ref{prop:att-energy-rate}, while the second has a mean squared error of order $M^{-1}$ due to the boundedness of the kernel. Combining these two bounds gives the following sufficient conditions for Assumption~\ref{assump:generator_rate}.

\begin{corollary}
    \label{prop:att-assumption2}
    Suppose the conditions of Corollary~\ref{prop:att-energy-rate} and Assumption~\ref{ass:att-kernel} hold for both $S=X,Y$, with $M^{-1}=O[\{\log(en)/n\}^{\zeta_S}]$. Then, for $S\in\{X,Y\}$ and all sufficiently large $n$,
    \begin{equation}
        \label{eq:att-final-kernel-rate}
        \mathbb E\|\wh g_S(Z^\circ)-g_S(Z^\circ)\|_{\mh_S}^2
        \leq C\left\{\frac{\log(en)}{n}\right\}^{\zeta_S}.
    \end{equation}
    Consequently, if $\zeta_X+\zeta_Y>1$, then Assumption~\ref{assump:generator_rate} holds with $\alpha_1=\zeta_X/2-\epsilon$ and $\alpha_2=\zeta_Y/2-\epsilon$ for any sufficiently small $\epsilon>0$.
\end{corollary}

The condition $\zeta_X+\zeta_Y>1$ allows a lower degree of smoothness for one conditional generator to be compensated for by a higher degree of smoothness for the other, reflecting the double robustness property discussed in Section~\ref{sec:asymptotic_theory}. When $\gamma_X=\gamma_Y=\gamma$, this condition simplifies to $\gamma>\nu/\{2(\nu-1)\}$. As $\nu$ increases, the smoothness requirement becomes weaker and approaches $\gamma>1/2$ as $\nu\to\infty$, corresponding to the i.i.d.\ rate in Corollary~4.2 of \citet{ChaiFanGu2026}. Thus, stronger temporal dependence requires greater smoothness of the conditional generators to achieve the estimation accuracy needed for valid testing. The relevant smoothness is measured relative to the input dimensions of the constituent functions, rather than the ambient dimension $d_\xi+d_Z$, which is particularly useful when the conditioning variable contains multiple lagged observations.

\section{Simulations}
\label{sec:simulations}

We examine the finite-sample size and power of SN in three settings: testing the Markov property, distributional Granger causality and exogeneity. The last setting involves a contemporaneous conditional independence restriction with serially correlated shocks.

Throughout the simulations, we use Gaussian kernels with bandwidths chosen by the median heuristic \citep[Section~8]{gretton2012kernel} and two contiguous folds of equal size. We draw $M=100$ synthetic samples per observation and use the one-sided rejection rule $\wh T_n>q_{0.95}=\sqrt{28.31}\approx5.32$, where $28.31$ is the 90\% quantile of $(T^\dagger)^2$ tabulated in \citet{lobato2001}. SN(Oracle) draws from the true conditional distributions, whereas SN(Diffusion) and SN(Engression) use fitted conditional diffusion models and engression \citep{shen2025engression}, respectively. Unless otherwise specified, each design uses 500 replications, and rejection rates are reported in percent at the 5\% nominal level.

\subsection{Testing the Markov property}
\label{subsec:sim_markov}

We consider the vector autoregressive model (Model~1) of \citet{zhou2023testing}, $W_t=A_1W_{t-1}+A_2W_{t-2}+A_3W_{t-3}+\varepsilon_t$, where $W_t,\varepsilon_t\in\mathbb R^3$, the entries of $\varepsilon_t$ are i.i.d.\ $\mathcal N(0,0.5)$, and the coefficient matrices $A_1,A_2,A_3$ are given in Appendix~A. The process $\{W_t\}$ is Markov of order $K=3$. For $k\ge 1$, let $W^{(k)}_t=(W_t^\top,\ldots,W_{t+k-1}^\top)^\top\in\mathbb R^{3k}$ stack $k$ consecutive observations. The stacked series $\{W^{(k)}_t\}$ is first-order Markov if and only if $k\ge K$. Following \citet{zhou2023testing}, we test the first-order Markov property of $\{W^{(k)}_t\}$ sequentially for $k=1,\ldots,5$, and the estimated order is the smallest $k$ at which $H_0$ is not rejected. The rejection rates for $k<3$ therefore measure power, and those for $k\ge 3$ measure size. We consider $T\in\{500,1000\}$.

We compare SN with the test of \citet{zhou2023testing}, hereafter
referred to as CCF. The CCF test takes the maximum of doubly robust
statistics based on conditional characteristic functions over lags
$q=2,\ldots,Q$ and randomly sampled frequency pairs. It employs
mixture density networks to estimate the forward and backward
conditional distributions and a multiplier bootstrap to obtain
critical values. Following the simulation settings of
\citet{zhou2023testing}, we set $Q=10$ and $M=100$.

For SN, we apply the conditional independence restriction
in \eqref{eq1} with $q=Q=10$ to $\{W^{(k)}_t\}$.
Since consecutive stacked vectors share $k-1$ observations,
this amounts to testing
\[
W_{t+k+9} \indep (W_t,\ldots,W_{t+8})
\mid (W_{t+9},\ldots,W_{t+k+8}).
\]
Thus, both tests use the same maximum lag, but SN incorporates
the nine past observations jointly, whereas CCF takes a maximum
over lag-specific statistics. Further implementation details for
both tests are provided in Appendix~A.

\begin{table}[!htbp]
\centering
\caption{Empirical rejection rates (\%) of the sequential Markov tests for the VAR model of order $K=3$, based on 500 replications at the 5\% nominal level. Rows with $k<3$ report power and rows with $k\ge 3$ report size. }
\label{tab:sim_markov}
\small
\setlength{\tabcolsep}{5pt}
\begin{tabular}{c rrrr c rrrr}
\toprule
 & \multicolumn{4}{c}{$T=500$} & & \multicolumn{4}{c}{$T=1000$} \\
\cmidrule(lr){2-5}\cmidrule(lr){7-10}
 & & \multicolumn{3}{c}{SN} & & & \multicolumn{3}{c}{SN} \\
\cmidrule(lr){3-5}\cmidrule(lr){8-10}
$k$ & CCF & Oracle & Diffusion & Engression & & CCF & Oracle & Diffusion & Engression \\
\midrule
1 &  94.4 & 100.0 & 100.0 & 100.0 & & 100.0 & 100.0 & 100.0 & 100.0 \\
2 &  23.6 & 100.0 &  99.6 & 100.0 & &  83.8 & 100.0 & 100.0 & 100.0 \\
\midrule
3 &   4.8 &   4.8 &   7.8 &   5.8 & &   6.2 &   5.0 &   6.4 &   4.8 \\
4 &   4.4 &   4.0 &   4.6 &   6.6 & &   4.2 &   5.0 &   6.0 &   5.0 \\
5 &   5.4 &   4.0 &   4.0 &   7.6 & &   5.0 &   5.4 &   6.0 &   4.2 \\
\bottomrule
\end{tabular}
\end{table}

For $k\ge3$, CCF and SN(Oracle) have rejection rates between 4.0\% and 6.2\% at both sample sizes (Table~\ref{tab:sim_markov}). The feasible SN tests are mildly oversized in some cases at $T=500$, but their rejection rates are between 4.2\% and 6.4\% at $T=1000$. The size distortions of the feasible tests are smaller at $T=1000$.

All tests have high power at $k=1$. The case $k=2$, which omits only the third lag, distinguishes the methods: the power of CCF increases from 23.6\% to 83.8\% as $T$ increases from 500 to 1000, whereas all three versions of SN attain at least 99.6\% power at both sample sizes. The feasible SN tests perform nearly identically to the oracle in this design.

\subsection{Testing Granger causality}
\label{subsec:sim_granger}

For two univariate series $\{X_t\}$ and $\{Y_t\}$, we test the finite-lag version of distributional Granger noncausality introduced in Section~\ref{sec:introduction},
\begin{equation}
\label{eq:sim_granger}
H_0:\ Y_t\indep (X_{t-1},\ldots,X_{t-L_X})\mid (Y_{t-1},\ldots,Y_{t-L_Y})
\end{equation}
for given lag orders $L_X$ and $L_Y$.

Besides SN, we consider three competing tests. DRGCT \citep{hui2025granger} tests Granger noncausality in mean, namely $\mathbb E(Y_t\mid X_{t-1},\ldots,X_{t-L_X},Y_{t-1},\ldots,Y_{t-L_Y})=\mathbb E(Y_t\mid Y_{t-1},\ldots,Y_{t-L_Y})$. It estimates the conditional mean of $Y_t$ by a multilayer perceptron and the conditional characteristic function of the lags of $X$ by a mixture density network, and it obtains critical values by a multiplier bootstrap. CCF applies the doubly robust statistic of \citet{zhou2023testing} to \eqref{eq:sim_granger}, with the conditional characteristic functions of $Y_t$ and of $(X_{t-1},\ldots,X_{t-L_X})$ given $(Y_{t-1},\ldots,Y_{t-L_Y})$ estimated from mixture density network generators. GTCM \citep{shi2026conditional} regresses $Y_t$ and a dictionary of polynomial transformations of the lags of $X$ on the conditioning history, and aggregates the sample covariances of the resulting residuals into Wald-type statistics. We use its adaptive version, which maximizes over nested lag--degree subsets of the dictionary and is calibrated by Gaussian simulation. We report GTCM without weights (UW), with estimated precision weights (WLS), and with precision weights computed from the true conditional variance of the innovations (Oracle). Implementation details of the competing tests are given in Appendix~A.

We consider two settings. Setting~A follows the designs of \citet{hui2025granger}, with lag order one ($p=q=L_X=L_Y=1$). The data-generating processes and coefficients are given in Appendix~A.2.1 (Tables~7 and 8). The innovations $\varepsilon_{1,t}$ and $\varepsilon_{2,t}$ are i.i.d.\ $\mathcal N(0,\sigma_0^2)$ with $\sigma_0^2=1$, and $T=500$. Under S1 and S2, $X$ does not Granger-cause $Y$; under P1--P5, it does so in distribution. In P1--P3, $X_{t-1}$ enters the conditional mean of $Y_t$ additively. In P4, it enters through the interaction $X_{t-1}Y_{t-1}$. We add the design P5, in which $X_{t-1}$ affects only the conditional variance of $Y_t$. Under P5, $X$ Granger causes $Y$ in distribution but not in mean.

In Setting~B, we adopt the primary design of \citet{shi2026conditional},
\begin{align*}
Y_t &= 0.45\,Y_{t-1} - 0.10\,Y_{t-2} + 0.15\tanh(2Y_{t-1}Y_{t-2}) + \beta X_{t-1} + \varepsilon_t,\\
X_t &= 0.20\,X_{t-1} - 0.05\,X_{t-2} + 0.45\tanh(2Y_tY_{t-1}) + u_t,
\end{align*}
where $u_t$ are i.i.d.\ $\mathcal N(0,0.2)$ and, conditionally on the past, $\varepsilon_t\sim\mathcal N(0,\sigma_t^2)$ with $\sigma_t^2=\sigma_L^2+(\sigma_H^2-\sigma_L^2)\{1+\exp(-4Y_{t-2})\}^{-1}$, where $\sigma_L^2=0.4/(1+R_\sigma)$ and $\sigma_H^2=R_\sigma\sigma_L^2$.
We set $T=2500$, $R_\sigma=4$, $L_X=8$ and $L_Y=2$, and let $\beta=\delta/\sqrt{T}$ with $\delta\in\{0,3.5\}$, where $\delta=0$ corresponds to $H_0$. This setting is demanding for nuisance estimation in two ways. Under $H_0$, the same nonlinear function of the history of $Y$ drives both $X_t$ and $Y_{t+1}$, so an inaccurately learned conditional distribution leaves residual dependence between them. In addition, the innovations of $Y$ are conditionally heteroscedastic. Under the alternative, the effect of $X$ on $Y$ is a small linear term at lag one, with $\beta=0.07$.

\begin{table}[!htbp]
\centering
\caption{Empirical rejection rates (\%) for testing Granger causality, based on 500 replications at the 5\% nominal level.}
\label{tab:sim_granger}
\small
\setlength{\tabcolsep}{5pt}
\renewcommand{\arraystretch}{1.15}
\begin{tabular}{@{}lrrrrrrrr@{}}
\toprule
 & & & \multicolumn{3}{c}{SN} & \multicolumn{3}{c}{GTCM} \\
\cmidrule(lr){4-6}\cmidrule(l){7-9}
Design & DRGCT & CCF & Oracle & Diffusion & Engression & UW & WLS & Oracle \\
\midrule
\multicolumn{9}{@{}l}{\textit{Setting A: $T=500$, $(L_X,L_Y)=(1,1)$, $\sigma_0^2=1$}} \\
\addlinespace[3pt]
S1 &   2.8 &   4.2 &   3.8 &   3.6 &   5.8 &   2.8 &   2.6 &   2.8 \\
S2 &   3.8 &   4.8 &   3.6 &   3.4 &   4.2 &   2.8 &   3.4 &   2.8 \\
P1 & 100.0 & 100.0 & 100.0 & 100.0 & 100.0 & 100.0 & 100.0 & 100.0 \\
P2 & 100.0 & 100.0 & 100.0 & 100.0 &  99.8 & 100.0 & 100.0 & 100.0 \\
P3 & 100.0 &  99.6 & 100.0 &  99.6 &  99.6 & 100.0 & 100.0 & 100.0 \\
P4 & 100.0 &  37.6 &  99.6 &  99.6 &  99.6 &   2.0 &   3.6 &   2.0 \\
P5 &   3.0 & 100.0 & 100.0 &  99.8 & 100.0 &   2.8 &   2.0 &   4.6 \\
\midrule
\multicolumn{9}{@{}l}{\textit{Setting B: $T=2500$, $(L_X,L_Y)=(8,2)$, $R_\sigma=4$}} \\
\addlinespace[3pt]
$\delta=0$   &  6.4 &  5.8 &  4.4 &  5.2 &  5.8 &  7.0 &  6.0 &  6.2 \\
$\delta=3.5$ & 45.6 & 13.2 & 26.2 & 27.6 & 30.0 & 81.0 & 85.2 & 88.6 \\
\bottomrule
\end{tabular}
\end{table}

In Setting~A (Table~\ref{tab:sim_granger}), all tests control size under S1 and S2 and have power of at least 99.6\% under P1--P3. The differences arise under P4 and P5. Under P4, the joint distribution is invariant to changing the sign of the entire $Y$ series. The conditional covariance between $Y_t$ and a transformation of $X_{t-1}$ is therefore an odd function of $Y_{t-1}$, so that averaging it with an even weight leads to cancellation. GTCM has little power in this case, while DRGCT and SN avoid cancellation by interacting with the conditioning variable through $e^{i\mu^\top Y_{t-1}}$ and $\cK_Z$, respectively. CCF, which targets weak conditional independence \citep[Section~4.2]{zhou2023testing}, has some power through its characteristic-function transformations but does not explicitly interact with the conditioning variable. Under P5, $X$ affects the conditional variance but not the conditional mean of $Y$. Consequently, DRGCT and GTCM have rejection rates close to the nominal level, while CCF and SN have power close to one.

In Setting~B, all tests have null rejection rates between 4.4\% and 7.0\%. GTCM is the most powerful under the alternative: its power increases from 81.0\% without weighting to 85.2\% with estimated weights and 88.6\% with oracle weights. This alternative, a small linear effect of one lag of $X$ under heteroscedastic noise, is particularly well suited to its adaptive search and weighting. In contrast, SN tests the joint conditional distributional restriction involving all eight lags of $X$, and attains power between 26.2\% and 30.0\%. Its omnibus target, sample splitting and self-normalization can thus entail a loss of power against targeted mean alternatives. The two feasible SN tests perform similarly to SN(Oracle) in both settings.

\subsection{Testing exogeneity}
\label{subsec:exog}

\begin{figure}[!htbp]
    \centering
    \begin{minipage}[c]{0.34\linewidth}
        \centering
        \begin{tikzpicture}[x=1.5cm, y=1cm, inner sep=3pt,
                            >=stealth, line width=.45pt]
            \node (Z) at (0,0) {$Z_t$};
            \node (X) at (1,0) {$X_t$};
            \node (Y) at (2,0) {$Y_t$};
            \node (E) at (1,1) {$\varepsilon_t$};
            \node (U) at (2,1) {$U_t$};
            \draw[->] (Z) -- (X);
            \draw[->] (X) -- (Y);
            \draw[->] (E) -- (X);
            \draw[->] (U) -- (Y);
            \draw[->,dashed] (E) --
                node[above,font=\scriptsize] {$\eta>0$} (U);
        \end{tikzpicture}
    \end{minipage}\hfill
    \begin{minipage}[c]{0.63\linewidth}
        \caption{Causal structure of the exogeneity designs.
        The dashed arrow is absent under $H_0$ ($\eta=0$)
        and present under $H_1$ ($\eta>0$), in which case
        $X_t$ and $U_t$ share the common shock $\varepsilon_t$.
        The additional interaction between $\xi_t$ and
        $\varepsilon_t$ in E2 under the alternative is not shown.}
        \label{fig:exog_dag}
    \end{minipage}
\end{figure}
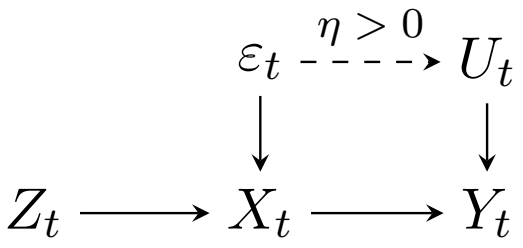

Consider the structural model $Y_t=g(X_t,U_t)$, where $X_t$ is a potentially endogenous regressor, $U_t$ is an unobserved structural error, and $Z_t$ is an instrumental variable satisfying $Z_t\notindep X_t$ and $Z_t\indep U_t$ under the null hypothesis. In the simulation designs considered below, the parameter $\eta\geq 0$ controls the degree of endogeneity by governing the dependence between $X_t$ and $U_t$ through a common shock $\varepsilon_t$, as illustrated in Figure~\ref{fig:exog_dag}.

When $\eta=0$, joint exogeneity $U_t\indep(X_t,Z_t)$ implies $Y_t\indep Z_t\mid X_t$. When $\eta>0$, the common shock makes $Z_t$ and $U_t$ dependent given $X_t$. In each design, the conditional mean of $Y_t$ given $(X_t,Z_t)$ then varies with $Z_t$ at fixed $X_t$ on a set of positive probability.

Thus, within these designs, testing for exogeneity amounts to testing the following conditional independence hypothesis:
\begin{equation}
\label{eq:sim_exog}
    H_0:\; Y_t\indep Z_t\mid X_t \quad (\eta=0)
    \qquad \text{versus} \qquad
    H_1:\; Y_t\notindep Z_t\mid X_t \quad (\eta>0).
\end{equation}

Besides SN, we consider two competing tests. CCF \citep{zhou2023testing} uses mixture density networks (MDN) to generate samples from the conditional distributions of $Y_t$ and $Z_t$ given $X_t$. We also report CCF(Oracle), which replaces the fitted generators with draws from the true conditional distributions and leaves the rest of the test unchanged. SM \citep{wang2018characteristic} uses local polynomial regression. We report results based on its asymptotic $\mathcal N(0,1)$ critical value and on a bootstrap with $B=100$ replications.

We adapt the design of \citet{blundell2007exogeneity} by replacing the i.i.d.\ shocks with serially correlated shocks. In E1 and E2, let $\{\zeta_t\}$, $\{\varepsilon_t\}$, and $\{\nu_t\}$ be mutually independent stationary Gaussian AR(1) processes, each with coefficient $\phi$ and i.i.d.\ $\mathcal N(0,1-\phi^2)$ innovations. We set
\[
  \xi_t=\rho\,\zeta_t+\sqrt{1-\rho^2}\,\varepsilon_t,\qquad
  X_t=\Phi_{\mathrm N}(\xi_t),\qquad Z_t=\Phi_{\mathrm N}(\zeta_t),\qquad
  Y_t=\theta_0+\theta_1X_t+\sigma_U U_t,
\]
where $\Phi_{\mathrm N}$ is the standard normal distribution function, applied componentwise to vector-valued arguments. Throughout, we set $\theta_0=0$, $\theta_1=0.5$, $\sigma_U=0.2$, $\rho=0.7$ and $\phi=0.5$. In E1 and E2, $T=500$. The two designs differ only in the specification of $U_t$:
\[
\begin{aligned}
  \text{E1:}\quad U_t &=\eta\,\varepsilon_t+\sqrt{1-\eta^2}\,\nu_t,\\
  \text{E2:}\quad U_t &=\eta\,\frac{\xi_t\varepsilon_t-\sqrt{1-\rho^2}}{\sqrt{2-\rho^2}}
      +\sqrt{1-\eta^2}\,\nu_t.
\end{aligned}
\]
In both designs, $\mathbb E U_t=0$ and $\operatorname{Var}(U_t)=1$ for every $\eta\in[0,1]$. In E2, the centering and scaling follow from $\mathbb E(\xi_t\varepsilon_t)=\sqrt{1-\rho^2}$ and $\operatorname{Var}(\xi_t\varepsilon_t)=2-\rho^2$. E1 and E2 coincide at $\eta=0$, so they share the same null replications.

In E1, $Z_t\indep U_t$ for every $\eta$, but $X_t$ is endogenous when $\eta>0$. The alternative induces a location shift in the conditional distribution of $Y_t$ given $(X_t,Z_t)$, and the conditional covariance of $U_t$ and $\zeta_t$ given $\xi_t$ is negative throughout the support. In E2, the interaction between $\xi_t$ and $\varepsilon_t$ makes $X_t$ endogenous in mean even though $U_t$ is uncorrelated with $\xi_t$. The instrument satisfies $\mathbb E(U_t\mid Z_t)=0$ but is not independent of $U_t$ under the alternative. Unlike E1, the conditional covariance of $U_t$ and $\zeta_t$ changes sign at the median of $X_t$ and averages to zero. See Appendix~A.3 for the conditional moment formulas.

E3 extends E1 to $d=5$ regressors and five instruments. The components of $\zeta_t,\varepsilon_t\in\mathbb R^5$ and the scalar $\nu_t$ follow 11 mutually independent stationary Gaussian AR(1) processes with the same coefficient $\phi$ as in E1. We define $\xi_t$, $X_t$ and $Z_t$ componentwise as in E1 and set
\[
  U_t=\eta\,\bar\varepsilon_t+\sqrt{1-\eta^2}\,\nu_t,\qquad
  \bar\varepsilon_t=\frac{1}{\sqrt 5}\sum_{j=1}^5\varepsilon_{t,j},\qquad
  Y_t=\theta_0+\frac{\theta_1}{\sqrt 5}\sum_{j=1}^5 X_{t,j}+\sigma_U U_t.
\]
As in E1, $Z_t\indep U_t$ for every $\eta$, but all five regressors are endogenous under the alternative. The location shift is spread evenly over the five instruments, and the conditional variance is the same as in E1 (Appendix~A.3). The generators must estimate the conditional distributions of a five-dimensional $Z_t$ and a scalar $Y_t$, both given a five-dimensional $X_t$. We use $T=1000$ in E3.

The implementation settings specific to these designs, including the diffusion architecture and bandwidths for SM, are given in Appendix~A.3.

\begin{table}[!htbp]
\centering
\caption{Empirical rejection rates (\%) for testing exogeneity, based on 500 replications at the 5\% nominal level. Size-adjusted power (\%) is reported in parentheses.}
\label{tab:sim_exog}
\small
\setlength{\tabcolsep}{3pt}
\renewcommand{\arraystretch}{1.05}
\begin{adjustbox}{max width=\linewidth}
\begin{tabular}{@{}r*{7}{r@{\,}r}@{}}
\toprule
 & \multicolumn{4}{c}{CCF} & \multicolumn{6}{c}{SN} & \multicolumn{4}{c}{SM} \\
\cmidrule(lr){2-5}\cmidrule(lr){6-11}\cmidrule(l){12-15}
$\eta$ & \multicolumn{2}{c}{MDN} & \multicolumn{2}{c}{Oracle}
 & \multicolumn{2}{c}{Oracle} & \multicolumn{2}{c}{Diffusion}
 & \multicolumn{2}{c}{Engression} & \multicolumn{2}{c}{Asymptotic}
 & \multicolumn{2}{c}{Bootstrap} \\
\midrule
\multicolumn{15}{@{}l}{\textit{Design E1: $d=1$, $T=500$}} \\
\addlinespace[3pt]
$0.00$ & 7.6 &  & 8.6 &  & 5.4 &  & 6.0 &  & 6.0 &  & 13.8 &  & 9.4 &  \\
$0.10$ & 20.0 & (13.2) & 17.2 & (12.0) & 10.6 & (9.2) & 9.6 & (7.6) & 10.2 & (7.2) & 17.2 & (6.2) & 11.4 & (4.6) \\
$0.15$ & 31.0 & (24.4) & 33.4 & (21.2) & 17.2 & (15.2) & 15.8 & (14.0) & 16.6 & (13.0) & 24.2 & (11.8) & 17.2 & (8.6) \\
$0.20$ & 48.0 & (37.0) & 52.0 & (38.8) & 27.4 & (25.2) & 25.4 & (22.2) & 26.4 & (20.2) & 37.6 & (21.6) & 27.6 & (16.6) \\
$0.25$ & 65.8 & (55.2) & 68.6 & (56.0) & 42.6 & (40.0) & 39.4 & (35.8) & 38.4 & (33.6) & 59.2 & (36.6) & 47.2 & (29.8) \\
\midrule
\multicolumn{15}{@{}l}{\textit{Design E2: $d=1$, $T=500$}} \\
\addlinespace[3pt]
$0.00$ & 7.6 &  & 8.6 &  & 5.4 &  & 6.0 &  & 6.0 &  & 13.8 &  & 9.4 &  \\
$0.40$ & 14.8 & (10.4) & 14.8 & (8.6) & 38.8 & (37.4) & 31.2 & (27.8) & 32.2 & (26.8) & 63.4 & (39.2) & 49.6 & (31.0) \\
$0.50$ & 19.0 & (13.0) & 20.0 & (11.8) & 59.6 & (55.6) & 47.2 & (43.0) & 45.2 & (38.2) & 86.8 & (69.0) & 77.2 & (56.6) \\
$0.60$ & 24.4 & (17.8) & 27.0 & (17.2) & 80.4 & (78.2) & 68.2 & (65.4) & 68.2 & (60.4) & 96.6 & (91.4) & 91.6 & (83.4) \\
$0.70$ & 32.6 & (25.6) & 36.2 & (25.4) & 93.6 & (92.6) & 87.0 & (82.6) & 85.6 & (78.6) & 99.6 & (98.2) & 98.6 & (96.4) \\
\midrule
\multicolumn{15}{@{}l}{\textit{Design E3: $d=5$, $T=1000$}} \\
\addlinespace[3pt]
$0.00$ & 17.0 &  & 15.8 &  & 4.0 &  & 5.8 &  & 6.4 &  & 0.0 &  & 14.0 &  \\
$0.10$ & 18.0 & (5.2) & 18.8 & (8.2) & 8.2 & (10.2) & 8.0 & (6.4) & 12.6 & (10.0) & 0.0 & (5.8) & 12.8 & (2.8) \\
$0.20$ & 40.8 & (19.2) & 43.6 & (25.8) & 30.0 & (32.8) & 25.0 & (19.2) & 34.4 & (26.8) & 0.0 & (6.4) & 13.6 & (3.4) \\
$0.30$ & 72.0 & (47.2) & 79.8 & (60.2) & 69.8 & (73.2) & 59.2 & (50.8) & 69.4 & (60.6) & 0.0 & (6.4) & 14.4 & (3.8) \\
$0.40$ & 94.6 & (78.2) & 96.4 & (88.8) & 91.6 & (92.6) & 83.8 & (79.8) & 90.0 & (87.0) & 0.0 & (6.6) & 14.4 & (3.4) \\
$0.50$ & 99.6 & (96.6) & 99.6 & (99.2) & 98.4 & (98.8) & 94.8 & (93.6) & 97.4 & (96.4) & 0.0 & (6.4) & 15.0 & (3.8) \\
\bottomrule
\end{tabular}
\end{adjustbox}
\end{table}

Table~\ref{tab:sim_exog} reports the results. Under $H_0$, the rejection rates of the three versions of SN range from 5.4\% to 6.0\% in E1 and E2 and from 4.0\% to 6.4\% in E3.

Both versions of CCF overreject, particularly in E3, where the null rejection rates are 17.0\% for CCF(MDN) and 15.8\% for CCF(Oracle). The Markov null considered by \citet{zhou2023testing} gives rise to a martingale difference sequence of moment terms. The contemporaneous restriction in \eqref{eq:sim_exog}, however, allows these terms to be serially correlated. Under the null in E3, their lag-one autocorrelation is about 0.18 and their long-run variance is approximately 1.4 times the i.i.d.\ variance. The i.i.d.\ multiplier bootstrap thus underestimates the variability of the sample moments. With serially independent shocks ($\phi=0$), the null rejection rate of CCF(Oracle) falls to 5.0\% in both E1 and E3.

For SM, the bootstrap reduces the null rejection rate from 13.8\% to 9.4\% in E1 and E2. In E3, SM never rejects with asymptotic critical values and rejects in 14.0\% of the null replications with bootstrap critical values. The asymptotic test is sensitive to the bandwidth in this design. Additional sensitivity checks for SN and SM are reported in Appendix~A.3.

Given these differences in size, we also report size-adjusted power in parentheses. For each test and design, we use the empirical 95th percentile of the null statistics as the critical value. For both versions of CCF and the bootstrap version of SM, we instead use the empirical 5th percentile of the null $p$-values. In E3, the bootstrap $p$-values of SM are discrete, and the resulting cutoff of 0.01 gives a null rejection rate of 2.6\%.

In E1, CCF is the most powerful test. At $\eta=0.25$, the size-adjusted power of CCF is 55.2\% with estimated generators and 56.0\% with oracle generators, compared with 40.0\% for SN(Oracle), 35.8\% for SN(Diffusion) and 33.6\% for SN(Engression). The ranking of SN and CCF reverses in E2. At $\eta=0.7$, the size-adjusted power of SN ranges from 78.6\% to 92.6\%, whereas both versions of CCF have power of about 25\%. The change in the sign of the conditional covariance in E2 may lead to cancellation in the averaged moments used by CCF. SM has the highest size-adjusted power in E2, reaching 98.2\% and 96.4\% at $\eta=0.7$ for the asymptotic and bootstrap versions, respectively.

In E3, the rejection rates of SM vary little with $\eta$, whereas those of SN and CCF approach one as $\eta$ increases to 0.5. At $\eta=0.3$, SN(Engression) and SN(Oracle) have similar rejection rates before size adjustment (69.4\% and 69.8\%), but their size-adjusted power differs (60.6\% and 73.2\%). At the same value of $\eta$, the size-adjusted power is 50.8\% for SN(Diffusion), 47.2\% for CCF(MDN) and 60.2\% for CCF(Oracle).

\section{Real Data Application}
\label{sec:real_data}
\label{subsec:granger}
We revisit the price--volume application of \citet[Section~5]{hui2025granger}, testing for Granger causality between daily stock-index returns and trading volume in both directions. Additional applications to monthly temperatures and air quality are given in Appendix~B.

\paragraph{Data.}
We use the daily closing price $C_t$ and trading volume $\mathrm{Vol}_t$ of
three indices: the S\&P 500, the CSI 300 and the Nikkei 225. Price data run
from 27 September 2019 to 26 September 2024, the period studied by
\citet{hui2025granger}. The S\&P 500 and Nikkei 225 series are from Yahoo
Finance (tickers \texttt{\string^GSPC} and \texttt{\string^N225}). The CSI 300
index series is from Sina Finance (code \texttt{sh000300}), because Yahoo
Finance provides no history for the CSI 300 index. \citet{hui2025granger} do not
release their data, so these series are our reconstruction of their sample.
Yahoo Finance reports zero volume on two regular trading days, 24 May 2023 for
the S\&P 500 and 23 June 2020 for the Nikkei 225, and we drop those two days.

Following \citet{hui2025granger}, we analyze three overlapping three-year
subsamples: 27 September 2019--26 September 2022 (2019--22), 27 September
2020--26 September 2023 (2020--23) and 27 September 2021--26 September 2024
(2021--24). We also analyze the full five-year sample (2019--24).
Sample sizes are given in Table~9 in Appendix~B.1.

\paragraph{Transformations.}
We consider two transformations. The growth-rate specification (GR), as in \citet{hui2025granger}, uses $P_t=100(C_t/C_{t-1}-1)$ and $V_t=10(\mathrm{Vol}_t/\mathrm{Vol}_{t-1}-1)$.
The detrended log-level specification (LL) follows \citet{gallant1992stock,chuang2009causality}. Within each sample of length $T$, let $P_t=100\log(C_t/C_{t-1})$ and let $V_t$ be the residual from the least-squares regression of $\log\mathrm{Vol}_t$ on $\bigl(1,t/T,(t/T)^2\bigr)$. Both series are standardized to mean zero and unit variance within the sample, using the whole sample to estimate the trend and scaling parameters.

\paragraph{Hypotheses.}
For a cause $X_t$ and a response $Y_t$, where $(X_t,Y_t)$ is either
$(P_t,V_t)$ or $(V_t,P_t)$, and a lag order $p\in\{1,\dots,10\}$, let
$\mathbf X_{t,p}=(X_{t-1},\dots,X_{t-p})$ and
$\mathbf Y_{t,p}=(Y_{t-1},\dots,Y_{t-p})$. As in \citet{hui2025granger}, the same
lag order is used for the cause and for the response. DRGCT tests Granger noncausality in mean, $H_0^{\mathrm{mean}}:\mathbb E(Y_t\mid\mathbf Y_{t,p},\mathbf X_{t,p})=\mathbb E(Y_t\mid\mathbf Y_{t,p})$, whereas SN tests Granger noncausality in distribution, $H_0^{\mathrm{dist}}:Y_t\indep\mathbf X_{t,p}\mid\mathbf Y_{t,p}$.
We write $X\to Y$ for the alternative that $X$ Granger-causes $Y$. Each test
at lag order $p$ uses the $T-p$ observations for which all lags are
available.

\paragraph{Results.}
Tables~\ref{tab:pv_summary_GR} and~\ref{tab:pv_summary_LL} summarize whether each test yields at least one nominal 5\% rejection across the ten lag orders, with lag-specific $p$-values reported in Appendix~B.1 (Tables~10--13). For GR, we also report the DRGCT decisions of \citet{hui2025granger}. The summaries are descriptive: the nominal thresholds are not adjusted for the lag search and the three-year windows overlap. For the reconstructed samples, DRGCT decisions use median $p$-values over 20 runs, whereas SN decisions use $p$-values from a single run. We use SN-Engression and SN-Diffusion in the empirical tables to denote SN(Engression) and SN(Diffusion), respectively.

\begin{table}[!htbp]
\centering
\small
\setlength{\tabcolsep}{3pt}
\caption{Granger causality between price and volume, growth-rate specification (GR). \checkmark: the test rejects at the $5\%$ level for at least one lag order $p\in\{1,\dots,10\}$. Eng.\ and Diff.: SN-Engression and SN-Diffusion. Paper: the DRGCT decisions reported by \citet{hui2025granger}.}
\label{tab:pv_summary_GR}
\begin{adjustbox}{max width=\linewidth}
\begin{tabular}{llcccc cccc cccc }
\toprule
 & & \multicolumn{4}{c}{S\&P 500} & \multicolumn{4}{c}{CSI 300} & \multicolumn{4}{c}{Nikkei 225} \\
\cmidrule(lr){3-6}\cmidrule(lr){7-10}\cmidrule(lr){11-14}
Direction & Sample & Paper & DRGCT & Eng. & Diff. & Paper & DRGCT & Eng. & Diff. & Paper & DRGCT & Eng. & Diff. \\
\midrule
\multirow{4}{*}{$P\to V$} & 2019--22 & \checkmark & $\times$ & $\times$ & $\times$ & $\times$ & \checkmark & \checkmark & \checkmark & $\times$ & $\times$ & \checkmark & $\times$ \\
 & 2020--23 & \checkmark & $\times$ & $\times$ & $\times$ & \checkmark & \checkmark & \checkmark & \checkmark & $\times$ & \checkmark & \checkmark & $\times$ \\
 & 2021--24 & \checkmark & $\times$ & $\times$ & $\times$ & \checkmark & $\times$ & $\times$ & $\times$ & $\times$ & \checkmark & \checkmark & \checkmark \\
 & 2019--24 & -- & $\times$ & \checkmark & $\times$ & -- & \checkmark & $\times$ & $\times$ & -- & \checkmark & \checkmark & \checkmark \\
\midrule
\multirow{4}{*}{$V\to P$} & 2019--22 & $\times$ & $\times$ & $\times$ & $\times$ & $\times$ & $\times$ & $\times$ & $\times$ & $\times$ & $\times$ & $\times$ & $\times$ \\
 & 2020--23 & $\times$ & $\times$ & $\times$ & $\times$ & $\times$ & $\times$ & \checkmark & $\times$ & $\times$ & $\times$ & \checkmark & $\times$ \\
 & 2021--24 & $\times$ & $\times$ & $\times$ & $\times$ & \checkmark & $\times$ & \checkmark & $\times$ & $\times$ & $\times$ & $\times$ & $\times$ \\
 & 2019--24 & -- & $\times$ & \checkmark & $\times$ & -- & $\times$ & \checkmark & \checkmark & -- & \checkmark & \checkmark & \checkmark \\
\bottomrule
\end{tabular}
\end{adjustbox}
\end{table}

\begin{table}[!htbp]
\centering
\small
\setlength{\tabcolsep}{3pt}
\caption{Granger causality between price and volume, log-level specification (LL). \checkmark: the test rejects at the $5\%$ level for at least one lag order $p\in\{1,\dots,10\}$. Eng.\ and Diff.: SN-Engression and SN-Diffusion.}
\label{tab:pv_summary_LL}
\begin{adjustbox}{max width=\linewidth}
\begin{tabular}{llccc ccc ccc }
\toprule
 & & \multicolumn{3}{c}{S\&P 500} & \multicolumn{3}{c}{CSI 300} & \multicolumn{3}{c}{Nikkei 225} \\
\cmidrule(lr){3-5}\cmidrule(lr){6-8}\cmidrule(lr){9-11}
Direction & Sample & DRGCT & Eng. & Diff. & DRGCT & Eng. & Diff. & DRGCT & Eng. & Diff. \\
\midrule
\multirow{4}{*}{$P\to V$} & 2019--22 & \checkmark & $\times$ & \checkmark & \checkmark & \checkmark & \checkmark & $\times$ & $\times$ & $\times$ \\
 & 2020--23 & $\times$ & \checkmark & \checkmark & \checkmark & \checkmark & $\times$ & $\times$ & \checkmark & \checkmark \\
 & 2021--24 & $\times$ & \checkmark & \checkmark & $\times$ & $\times$ & $\times$ & $\times$ & \checkmark & \checkmark \\
 & 2019--24 & \checkmark & \checkmark & \checkmark & \checkmark & \checkmark & \checkmark & $\times$ & \checkmark & $\times$ \\
\midrule
\multirow{4}{*}{$V\to P$} & 2019--22 & $\times$ & \checkmark & \checkmark & $\times$ & \checkmark & \checkmark & $\times$ & \checkmark & \checkmark \\
 & 2020--23 & $\times$ & \checkmark & \checkmark & $\times$ & $\times$ & $\times$ & $\times$ & \checkmark & \checkmark \\
 & 2021--24 & $\times$ & $\times$ & \checkmark & $\times$ & $\times$ & \checkmark & $\times$ & \checkmark & \checkmark \\
 & 2019--24 & $\times$ & \checkmark & $\times$ & $\times$ & \checkmark & $\times$ & $\times$ & \checkmark & \checkmark \\
\bottomrule
\end{tabular}
\end{adjustbox}
\end{table}

The clearest evidence of volume-to-return predictability is for the Nikkei 225 under the detrended log-volume specification (Table~13). In the full sample, SN-Engression rejects distributional noncausality at all ten lag orders and SN-Diffusion rejects at nine, whereas the smallest DRGCT median $p$-value for mean noncausality is $0.058$. Both SN procedures also yield nominal rejections in each three-year window and, under the GR specification, at orders 3 and 5 in the full sample (Table~11). These findings suggest that past trading volume contains predictive information about the distribution of Nikkei returns beyond their own recent history. The contrast with DRGCT motivates further analysis of distributional features such as volatility, although the tests do not identify which features account for the rejections.

In the reverse direction, both SN procedures reject return-to-volume noncausality at lag orders 1 through 6 in the full Nikkei growth-rate sample, and DRGCT yields nominal rejections at orders 1 through 3 (Table~10). The evidence is less consistent for the other indices. \citet{hui2025granger} report return-to-volume rejections for the S\&P~500 in all three growth-rate windows, but in our reconstructed sample none of the three procedures yields a nominal rejection at any lag in those windows. For the CSI~300, both SN procedures reject volume-to-return noncausality in the full growth-rate sample, but at disjoint lag orders.

\FloatBarrier
\section{Conclusion}
\label{sec:conclude}

We have developed a nonparametric test of conditional independence for stationary time series that accommodates flexible conditional distribution estimation and serial dependence without resampling or long-run covariance estimation. The product-rate condition for asymptotic validity allows both conditional mean embeddings to be estimated at nonparametric rates. Our energy-risk bounds for engression further characterize how the smoothness of the conditional generators and the strength of temporal dependence jointly determine whether these rates can be attained. The simulation studies and the application to stock returns and trading volume illustrate the importance of testing full conditional independence when predictive relationships may not be reflected in the conditional mean.

There are several possible directions for future research. Our theoretical analysis assumes stationarity, whereas in many economic and financial applications, the conditional distributions and dependence structure may evolve over time. Extending the proposed test to locally stationary processes would allow us to study such time-varying predictive relationships. It would also be of interest to extend the convergence theory for engression to generators with unbounded outputs, particularly for modeling conditional distributions with heavy tails. Another question concerns the potential loss of power due to sample splitting and self-normalization. Developing alternative temporal splitting schemes and investigating how the choice of kernels and conditional generators affects the power of the test, while maintaining its asymptotic validity, are interesting topics for future research.
\bigskip

{\bf Declaration of generative AI and AI-assisted technologies in the manuscript preparation process.}
We developed the main methodological ideas and proof strategies but used GPT-6 Astra (OpenAI) and Gemini 4 Argon (Google) to assist with some routine technical arguments in the proofs. We also used GPT-6 Astra (OpenAI) and Opus 5.5 (Anthropic) to check the proofs, improve the writing, and write parts of the code for the simulation studies and empirical applications. We independently verified the mathematical arguments and computational results and take full responsibility for the manuscript, including the accuracy of its references.

{\small
\setlength{\bibsep}{0.2pt plus 0.3ex}

}

\end{document}